\documentclass[aps,pra,longbibliography,superscriptaddress,twocolumn,10pt,floatfix,nofootinbib,tightenlines]{revtex4-1}
\usepackage[final]{graphicx}
\usepackage{times,bbm,amsmath,amssymb}
\usepackage{epsfig,color}
\usepackage{xcolor}
\usepackage{hyperref}
\hypersetup{colorlinks = true}
\usepackage{cleveref}
\usepackage{microtype}
\usepackage[caption = false]{subfig}
\usepackage[greek,english]{babel}
\usepackage{thumbpdf,enumerate}
\usepackage{booktabs}
\usepackage{sidecap}
\usepackage[scaled=.8]{couriers}
\usepackage{multirow}
\usepackage{placeins}
\usepackage{relsize}
\usepackage{pst-grad,bm}
\usepackage{epigraph}
\usepackage{gensymb}
\usepackage{longtable}
\usepackage{ulem} 
\usepackage{acronym}
\usepackage{physics}
\usepackage{easyReview}
\usepackage[columnwise]{lineno}

\DeclareUnicodeCharacter{0301}{\'{e}}

\begin{document}

%\linenumbers
%\setlength\linenumbersep{0.2cm}

\vspace{10pt}

\title{Bloch oscillations and correlation revivals of high-dimensionally entangled particles}
%Quantum revivals of high-dimensional correlations in Bloch oscillations of entangled particles

\author{Nazanin Dehghan$^\dagger$}
\affiliation{Nexus for Quantum Technologies, University of Ottawa, K1N 6N5, Ottawa, ON, Canada}

\author{Alessio D'Errico$^\dagger$}\email{aderrico@uottawa.ca}
\affiliation{Nexus for Quantum Technologies, University of Ottawa, K1N 6N5, Ottawa, ON, Canada}
\affiliation{Institute for Quantum Studies, Chapman University, Orange, California 92866, USA}

\author{Maria Gorizia Ammendola}
\affiliation{Dipartimento di Fisica, Universit\`{a} degli Studi di Napoli Federico II, Complesso Universitario di Monte Sant'Angelo, Via Cintia, 80126 Napoli, Italy}
\affiliation{Scuola Superiore Meridionale, Via Mezzocannone, 4, 80138 Napoli, Italy}

\author{Daniel Deiros Hernández}
\affiliation{Nexus for Quantum Technologies, University of Ottawa, K1N 6N5, Ottawa, ON, Canada}

\author{Farzam Nosrati}
\affiliation{Nexus for Quantum Technologies, University of Ottawa, K1N 6N5, Ottawa, ON, Canada}

\author{Francesco Di Colandrea}
\affiliation{Dipartimento di Fisica, Universit\`{a} degli Studi di Napoli Federico II, Complesso Universitario di Monte Sant'Angelo, Via Cintia, 80126 Napoli, Italy}
\author{Filippo Cardano}
\affiliation{Dipartimento di Fisica, Universit\`{a} degli Studi di Napoli Federico II, Complesso Universitario di Monte Sant'Angelo, Via Cintia, 80126 Napoli, Italy}

\author{Andrew N. Jordan}
\affiliation{Institute for Quantum Studies, Chapman University, Orange, California 92866, USA}

\author{Ebrahim Karimi}
\affiliation{Nexus for Quantum Technologies, University of Ottawa, K1N 6N5, Ottawa, ON, Canada}
\affiliation{Institute for Quantum Studies, Chapman University, Orange, California 92866, USA}

%\maketitle 
\def\thefootnote{$\dagger$}\footnotetext{These authors contributed equally to this work.}\def\thefootnote{\arabic{footnote}}

\begin{abstract}
Bloch oscillations arise when waves propagating in periodic lattices are driven by a static external field, with an oscillation frequency proportional to the field strength. Here, we investigate Bloch oscillations of particle pairs exhibiting high-dimensional spatial entanglement. We show that, although the particles evolve independently, their spatial correlations revive at half the single-particle Bloch period for symmetric energy band dispersions, even when the individual particles remain spatially delocalized. We explain these revivals through the focusing of two-particle ray bundles in the relative coordinate. In composite lattices, the strength of the intermediate revival depends on the probability of finding the two particles in the same or different energy bands. Interband transitions give rise to a competing revival mechanism, as we demonstrate in a gapless lattice where Landau-Zener transitions at a Dirac point double both the single-particle and correlation-revival periods. We experimentally verify these predictions using a reprogrammable photonic platform, measuring spatial two-photon correlations with a time-stamping camera. Our findings predict analogous correlation revivals in solid-state systems, where electrons originating from Cooper pairs propagate coherently in semiconductor lattices under a static electric field.
\end{abstract}

\maketitle 

In the absence of disorder and defects, a static electric field applied to a crystalline solid induces an oscillatory motion of electron wavepackets known as Bloch oscillations (BOs)~\cite{bloch1929quantenmechanik,ashcroft1976solid}. In gapped systems, BOs dominate the dynamics in the adiabatic regime, where interband transitions are negligible~\cite{shevchenko2010landau}. Early experimental observations of BOs in solid-state systems were obtained using four-wave mixing in semiconductor superlattices~\cite{leo1992observation,feldmann1992optical}. BOs are now recognized as an important intraband mechanism for high-harmonic generation in solids~\cite{mcdonald2015interband,goulielmakis2022high}. They have been observed in a variety of physical systems with discrete translational symmetry, including optical and plasmonic waveguide arrays~\cite{PhysRevLetters83.4756,sapienza2003optical,corrielli2013fractional,block2014bloch}, photonic crystals~\cite{agarwal2004photon}, acoustic systems~\cite{PhysRevLetters104.197402}, atomic lattices~\cite{dahan1996bloch,genske2013electric,masi2021spatial}, and transmons~\cite{kurilovich2025quantum,song2024coherent}. Several of these platforms have enabled the study of BOs in more general settings, including quantum walks~\cite{PhysRevLetters111.160601,genske2013electric,d2021bloch,flurin2017observing}, non-Hermitian systems~\cite{longhi2022non,gao2024quantum}, and systems with nonlinear dynamics~\cite{PhysRevLetters83.4756,englebert2023bloch,rabec2025bloch}. BOs provide a means of studying topological phenomena~\cite{ramasesh2017direct,upreti2020topological,pan2023three}, developing interferometric schemes for metrology~\cite{carusotto2005sensitive,mcalpine2020excited}, and optically characterizing crystalline materials~\cite{goulielmakis2022high}. While BOs are typically discussed in the single-particle approximation, they can also occur in correlated systems. Particle-particle interactions can induce BOs in the absence of an underlying spatial lattice~\cite{meinert2017bloch,rabec2025bloch} or drive the collapse and revival of BOs~\cite{meinert2014interaction}, while particle statistics can influence the revival time~\cite{zhang2022observation}. BOs can also modify two-particle correlations in the absence of particle-particle interactions. Previous studies have investigated the evolution of $N00N$ states in waveguide arrays, with experimental demonstrations for $N=2$, where two photons are injected into a coherent superposition of two lattice sites~\cite{bromberg2010bloch,lebugle2015experimental}. In these systems, BOs induce transitions between particle bunching and antibunching.

Here, we consider a more general scenario in which two non-interacting particles exhibit high-dimensional spatial entanglement, being correlated in position $x$ and anticorrelated in momentum $q$. The initial state can be expressed as $\ket{\psi}\propto\sum_x\ket{x}_i\ket{x}_s$ or, for indistinguishable bosons in the same internal state, as a multimode $N00N$ state with $N=2$: $\ket{\psi}\propto\sum_x\ket{2_x,0_{x'\neq x}}$. When this state evolves in a periodic lattice under a static external field, the spatial correlations revive at intermediate times relative to the single-particle Bloch period. These intermediate revivals arise from the coherence of the initial two-particle state and are absent in an incoherent statistical mixture with identical initial position correlations when the single-particle dynamics remains delocalized. To explain this phenomenon, we introduce a two-particle ray picture that combines semiclassical Bloch trajectories while accounting for the initial correlations between the particles. For a single-band lattice with a symmetric dispersion relation, this description predicts that the relative distance between the two particles vanishes at half the single-particle Bloch period, $\tau_B/2$, corresponding to a refocusing of the trajectories. Our description can be extended to multiband systems, such as composite lattices, where relative band populations and interband transitions must be taken into account. In the adiabatic regime, the strength of the intermediate revival depends on the probability of finding the two particles in the same or different energy bands and can therefore be controlled through their initial internal state. We also investigate the regime in which interband Landau-Zener transitions dominate the dynamics near a Dirac point. In this gapless model, both the single-particle and two-particle correlation-revival periods are doubled. While individual particles must traverse the Brillouin zone twice to recover their initial states, their spatial correlations are restored after a single traversal.

We experimentally verify our theoretical predictions using photon pairs generated by spontaneous parametric down-conversion (SPDC), whose transverse spatial degrees of freedom exhibit high-dimensional entanglement. The biphoton state is sent through a reconfigurable quantum-walk setup that we recently demonstrated~\cite{ammendola2025compactprogrammablelargescaleoptical}. The platform consists of a sequence of programmable liquid-crystal spatial light modulators that allows us to simulate dynamics in two-band systems by applying selective phase transformations in different polarization subspaces. We investigate single-band and gapped two-band systems, as well as interband transitions in the presence of a Dirac point, using the same experimental setup. The output spatial correlations are measured with an event-based camera with nanosecond time resolution. While several experiments have investigated quantum walks of photon pairs~\cite{peruzzo2010quantum,PhysRevLetters112.143604,sansoni2012two,cardano2015quantum,defienne2016two,esposito2022quantum,fenwick2025multiphoton}, only a few have explored the evolution of high-dimensionally entangled input states. Previous experiments have investigated quantum walks of correlated and anticorrelated photons in the frequency domain~\cite{imany2020probing} and high-dimensionally entangled photons in the time-bin domain~\cite{monika2025quantum}. Here, we investigate the evolution of high-dimensional spatial correlations under an external driving field. Our theory can also be applied to electrons originated from Cooper pairs that move coherently through a semiconductor under a static electric field \cite{S-MOS2contacts}. %Our theory predicts similar correlation revivals in solid-state systems where electrons originating from Cooper pairs propagate coherently in semiconductor lattices under a static electric field.

%%%%%
The paper is organized as follows. We begin by describing in Section \ref{sec:I} the evolution of a correlated particle pair in a single-band lattice and then extend our results to composite lattices with multiple bands in Section \ref{sec:II}. In both cases, we first discuss the semiclassical model derived from the fully quantum model of the system, then show the experimental results. For composite lattices, we also investigate a gapless system in which the probability of interband transitions is non-negligible.  Finally, in Section \ref{sec:III}, we discuss the significance of our results and consider future prospects.

\section{Two-particle correlation revivals in a single-band lattice}\label{sec:I}
Let us consider two non-interacting but entangled particles undergoing Bloch oscillations in a one-dimensional lattice with one internal state per unit cell and, consequently, a single energy band. We first briefly review the semiclassical description of single-particle BOs. The discrete translational symmetry of the lattice imposes periodicity on the energy dispersion in momentum space. The quasi-momentum $q$ is defined within an interval of size $2\pi/a$, known as the Brillouin zone (BZ), where $a$ is the lattice spacing. In the following, we set $a=\hbar=1$ and choose $q\in(-\pi,\pi]$. Under the action of an external driving field, the semiclassical equations of motion are $dq(t)/dt=\omega_B$ and $dx/dt:=v(q(t))=dE(q(t))/dq$, where $E(q)$ is the energy dispersion and $v(q)$ is the group velocity. For a DC field, $\omega_B$ is constant and $q(t)=q+\omega_B t$, where $q$ denotes the initial quasi-momentum. The periodicity of the energy dispersion induces oscillatory dynamics with a characteristic period $\tau_B=2\pi/\omega_B$. The center of mass of a wavepacket narrowly peaked around $q$, with uncertainty $\Delta q\ll 2\pi$ and occupying approximately $1/\Delta q$ lattice sites, evolves as
\begin{equation}
    x(t)=x_0+\int_0^t v(q+\omega_B t')dt'.
    \label{eq:classicalBO}
\end{equation}
After one Bloch period, the wavepacket has sampled all group velocities across the BZ, whose average vanishes, and thus returns to its initial position. The simplest case is that of a lattice with only nearest-neighbor hopping $E(q)=E_0\cos(q)$ and $x(t)-x_0=(E_0/\omega_B)[\cos(q+\omega_B t)-cos(q)]$, which is zero for multiples of $\tau_B$ and for any $q$. 
An initially localized state can be described by a superposition of wavepackets with different initial quasi-momenta. Since all trajectories described by Eq.~\eqref{eq:classicalBO} return to their initial positions at $t=\tau_B$, the localized state also refocuses at this time.
%%%%
\begin{figure}[!htbp]
    \centering
    \includegraphics[width=0.9\columnwidth]{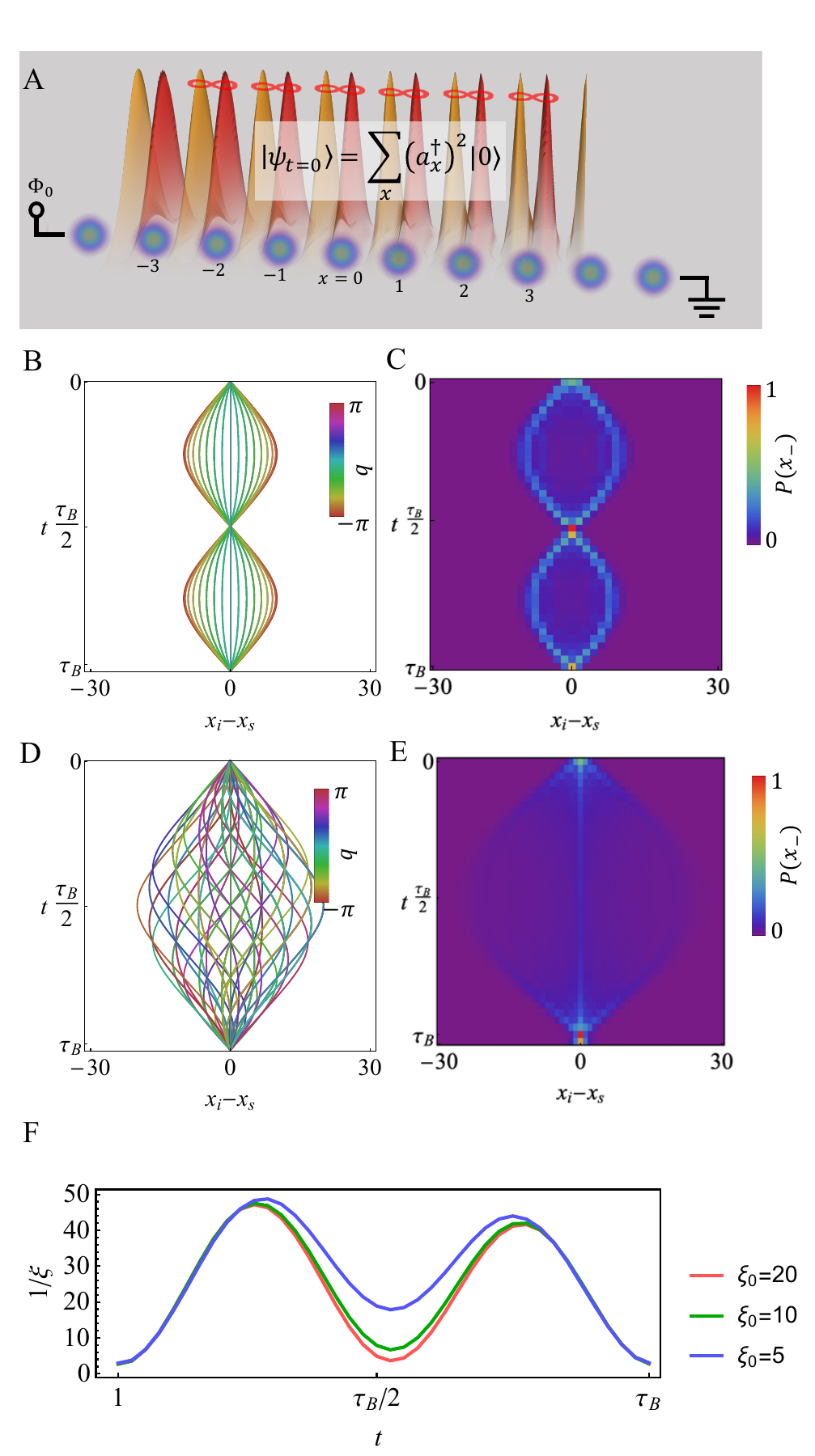}
    \caption{\textbf{Ray bundles of Bloch-oscillating particle pairs.}
    \textbf{A-} Schematic representation of the model. The two particles, represented by yellow and red wavefunctions, are initialized in a coherent superposition of states in which both particles occupy the same lattice site, as indicated by the expression for the initial state $\ket{\psi_{t=0}}$. Their subsequent evolution is driven by an external field, represented by a voltage drop $\Phi_0$.
    \textbf{B-} For initially position-correlated and momentum-anticorrelated particles, the two-particle ray bundles refocus in the relative coordinate at intermediate times $t=\tau_B/2$ besides the classically expected $t=\tau_B$.
    \textbf{C-} Corresponding probability distribution obtained from the full quantum evolution.
    \textbf{D-} Families of semiclassical trajectories of uncorrelated particle pairs refocus after $t=\tau_B$, as in single-particle evolution.
    \textbf{E-} Position correlations are not sufficient for intermediate time refocusing: if the state is initially mixed, correlated in position but not in momentum refocusing is observed at $t=\tau_B$. In all simulations, the energy dispersion is $E(q)=E_0\cos(q)$ (with $E_0=1$ in dimensionless units).
    \textbf{F-} Evolution of the inverse correlation strength $1/\xi(t)$ for different initial correlation strengths $\xi_0$. In this figure we set $\tau_B=40$. The intermediate correlation revival becomes more pronounced as the initial correlations increase.}
    \label{fig:caustics}
\end{figure}

%%%%%%%
For particle pairs, we are interested in the evolution of spatial correlations described by the joint probability distribution $P(x_i,x_s)$, where $x_i$ and $x_s$ denote the positions of the two particles. These correlations can be characterized by the marginal distributions along the sum and difference coordinates, $P(x_{\pm}):=\sum_{x_{\mp}}P(x_-,x_+)$, where $x_{\pm}=x_i\pm x_s$, and their respective variances, $(\Delta x_{\pm})^2=\langle x_{\pm}^2\rangle-\langle x_{\pm}\rangle^2$. The dimensionless ratio $\xi:=\Delta x_+/\Delta x_-$ characterizes the strength of the position correlations. We assume the particles to be initially anticorrelated in momentum space, with a wavefunction well approximated by $\psi(q_i,q_s)\propto\delta(q_i+q_s)$. The representation of this state in the lattice space is illustrated in Fig.~\ref{fig:caustics}A: the particles occupy the same lattice site, $\psi(x_i,x_s)\propto\delta_{x_i,x_s}$, while their common position is undefined. Such spatial correlations and momentum anticorrelations can arise for electrons forming Cooper pairs in superconductors~\cite{cooper,BCS,bouchiat1998quantum,PhysRevB.108.174506}, or for photon pairs generated by spontaneous parametric down-conversion ~\cite{Derrico_review}. In the following, we adopt the nomenclature of quantum optics and refer to the two particles as signal and idler.

To describe the dynamics of $x_{\pm}$ semiclassically, we introduce the concept of \textit{two-particle ray bundles}, which allows us to trace correlated trajectories and determine when the initial spatial correlations are restored. This picture can be derived from a full quantum description, detailed in Methods A. The initial momentum anticorrelations constrain the possible combinations of single-particle trajectories, and correlation revivals are expected near the intersections of families of two-particle rays in the relative coordinate. These intersections need not occur at integer multiples of $\tau_B$. We consider semiclassical trajectories of wavepackets with initial quasi-momenta $q$ and $-q$ and analyze the evolution of the relative coordinate $x_-(q,t):=\langle x_i-x_s\rangle$, where the average is evaluated over the evolved two-particle wavepacket $\ket{\psi_q(t)}$, initially narrowly peaked around the momentum pair $(q,-q)$. The spread of the two-particle ray bundle is determined by the distribution of trajectories associated with different values of $q$. A similar analysis can be carried out for $x_+(q,t)$. Correlation revivals are expected when the spread in the relative coordinate approaches zero while that in the sum coordinate remains finite. Assuming identical initial mean positions, the two-particle trajectory in the relative coordinate is
\begin{equation}
    x_-(q,t):=
    \int_0^t
    \left\{
    v(q+\omega_B t')-v(-q+\omega_B t')
    \right\}dt',
    \label{eq:GVdiff}
\end{equation}
where $v(q)=dE(q)/dq$ and $\omega_B=2\pi/\tau_B$. To evaluate Eq.~\eqref{eq:GVdiff}, we consider the Fourier expansion of the energy dispersion, $E(q)=\sum_{h=0}^{\infty} e_h\cos(hq)$, where only cosine terms are retained because $E(q)=E(-q)$ for the time-reversal-symmetric single-band systems considered here~\cite{ashcroft1976solid}. The relative coordinate is given by $x_-(q,t)=\sum_h e_h x_{-,h}(q,t)$, with $x_{-,h}(q,t)=\{\cos[h(\omega_B t+q)]-\cos[h(\omega_B t-q)]\}/\omega_B$. At times $t=n\tau_B/2=n\pi/\omega_B$, with $n\in\mathbb{N}$, all terms vanish independently of $q$. Thus, the condition $x_-(q,n\tau_B/2)=0$ is satisfied for any $q$ and any even energy dispersion. In the limit of perfect initial correlations, $\Delta x_-(n\tau_B/2)=0$, and the initial position-correlations are restored.

%%%%%%%
\begin{figure*}[!tp]
    \centering
    \includegraphics[width=\textwidth]{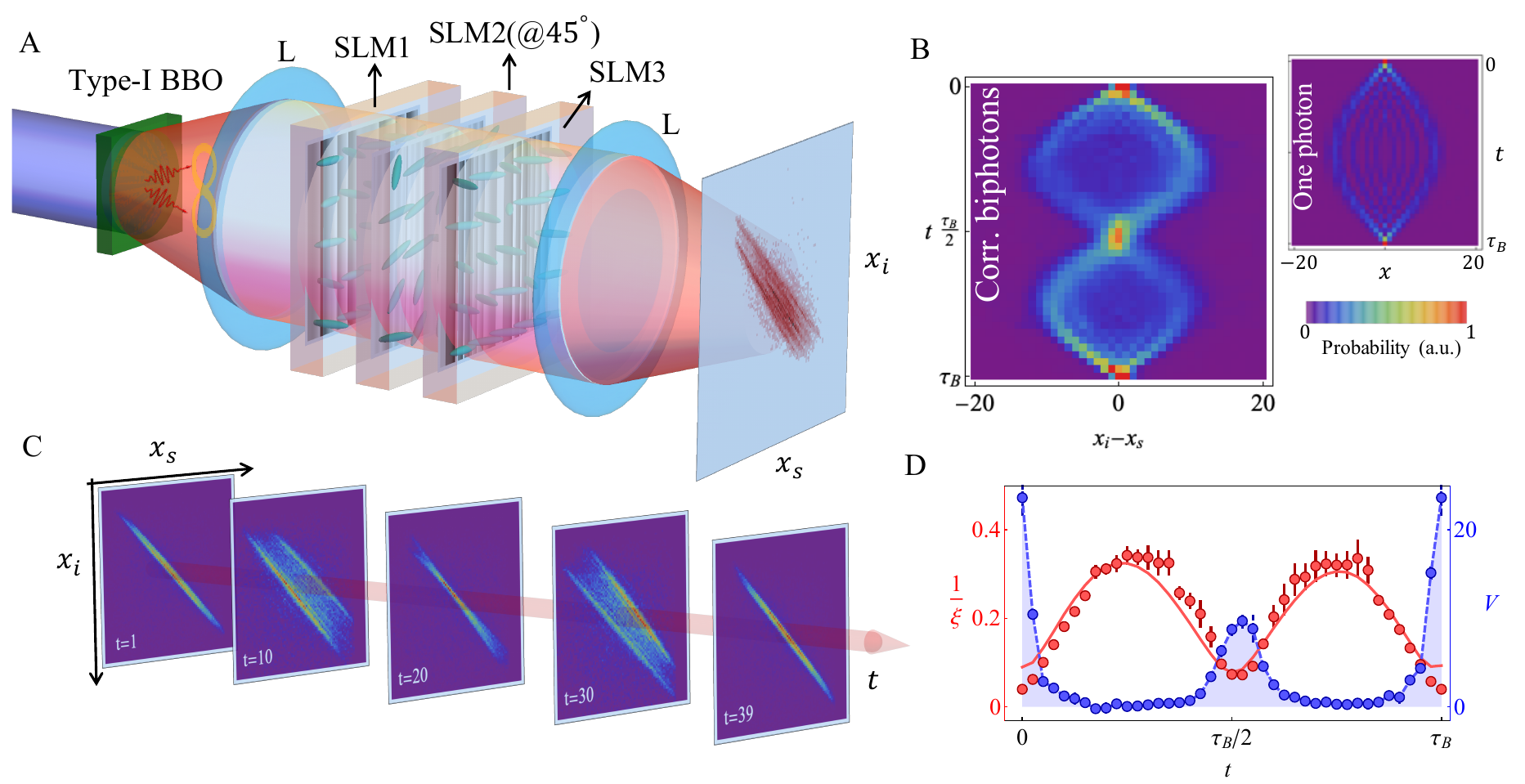}
    \caption{\textbf{Experimental setup and correlation revivals in a single-band lattice.}
    \textbf{A-} Schematic of the experimental setup. Entangled photon pairs are generated in a Type-I BBO crystal. A lens images the crystal's far field onto three liquid-crystal spatial light modulators (LC-SLMs). The detailed experimental layout is shown in Supplementary Fig.~S2 and Ref.~\cite{ammendola2025compactprogrammablelargescaleoptical}. Different lattice models and their corresponding time evolution are implemented by displaying appropriate phase patterns on the LC-SLMs. A second lens system transforms the output wavefunction into the lattice space, where spatially resolved coincidence measurements are performed using an event-based camera. The relative-coordinate distribution $\Gamma_-(x_i-x_s)$ is obtained from the measured joint spatial distribution $\Gamma(x_i,x_s)$.
    \textbf{B-} Comparison between the evolution of an initially localized single-particle state and the relative-coordinate distribution of entangled particle pairs. While the single-particle state refocuses at $t=\tau_B$, the position correlations of the particle pairs are restored also at $t=\tau_B/2$.
    \textbf{C-} Measured joint position distributions of the photon pairs at different evolution times, showing the disappearance and subsequent revival of spatial correlations.
    \textbf{D-} Evolution of the inverse correlation strength $1/\xi(t)$, compared with the theoretical predictions, together with the correlation parameter $V$. Error bars correspond to the standard deviation.}
    \label{fig:expcosq}
\end{figure*}
%%%%%%%

The two-particle ray picture therefore predicts correlation revivals at intervals of $\tau_B/2$, half the conventional Bloch period. While revivals at integer multiples of $\tau_B$ result from single-particle refocusing and are independent of the initial two-particle correlations, revivals at odd multiples of $\tau_B/2$ can occur in the absence of single-particle refocusing. This result can also be obtained directly from the quantum evolution of the entangled state. In the limit of perfect momentum anticorrelations, the dynamical phase accumulated by each two-particle momentum component after half the Bloch period is
\begin{align}
    \Phi_{dyn}(q)
    &=
    \int_0^{\tau_B/2}
    \left[
    E(q+\omega_B t')
    +E(-q+\omega_B t')
    \right]dt'
    \nonumber\\
    &=
    \frac{1}{\omega_B}
    \int_{-\pi}^{\pi}E(q')\,dq',
    \label{eq:halfperiodphase}
\end{align}
where the second equality follows from the even parity and periodicity of $E(q)$. Equation~\eqref{eq:halfperiodphase} shows that the accumulated dynamical phase is independent of the initial quasi-momentum $q$. Apart from a common translation in momentum space, the relative phases between the momentum components of the entangled state are restored, recovering the initial position correlations. In the absence of single-particle refocusing, these intermediate revivals result from the coherence of the initial entangled state. An incoherent statistical mixture with identical initial position correlations does not exhibit complete intermediate-time revivals. This distinction originates from the simultaneous position correlations and momentum anticorrelations of the entangled state.

Figure~\ref{fig:caustics} shows families of two-particle rays for entangled (B,C) and uncorrelated (D,E) particles, together with the corresponding evolution of the marginal probability distribution $P(x_-)$. For uncorrelated particles, obtained by replacing $q$ and $-q$ with independent quasi-momenta $q_i$ and $q_s$, refocusing occurs only at integer multiples of $\tau_B$ for the dispersion considered here. For entangled particles, an additional revival occurs at $t=\tau_B/2$. In panel E we show the simulated evolution of a mixed state that exhibits position correlations but no correlations in momentum (Methods B). The intermediate revival persists for finite initial correlation strengths, as shown in Fig.~\ref{fig:caustics}F, where we plot the evolution of the inverse correlation strength $1/\xi(t)$ for different initial values $\xi_0$. As the initial correlations decrease, the width of the relative-coordinate distribution at the intermediate revival increases. For these simulations, we considered a more realistic two-particle wavefunction of the form
\begin{equation}
    \psi(q_i,q_s)=
    \mathcal{P}_{w_p}(q_i+q_s)
    \Phi_{w_\pi}(q_i-q_s),
    \label{eq:SPDC}
\end{equation}
where $\mathcal{P}$ and $\Phi$ are smooth functions with characteristic widths $w_p$ and $w_\pi$, respectively~\cite{Derrico_review}. For the input profiles considered here, the initial correlation strength is proportional to the ratio $w_\pi/w_p$ (see Supplementary Fig.~S1 for additional examples). As the simulations and experiments considered a discrete-time dynamics, the intermediate time revival still occurs but at times offset from $\tau_B/2$. This is still predicted by the ray picture if we replace the integral in Eq. \eqref{eq:GVdiff} with a sum (see Methods A).

%%%%%%%%%%
\subsection{Experimental setup and results for single-band systems}
To experimentally verify the theoretical predictions discussed above, we generate frequency-degenerate entangled photon pairs through SPDC, which, in the thin-crystal limit, are well described by the biphoton wavefunction in Eq.~\eqref{eq:SPDC}. To reproduce the time evolution of particles in a lattice, we use the method presented in Ref.~\cite{ammendola2025compactprogrammablelargescaleoptical}, in which a sequence of three liquid-crystal spatial light modulators (LC-SLMs) implements a momentum-dependent unitary operator acting on the polarization of the photons. Figure~\ref{fig:expcosq}A shows a schematic of the experiment, while the detailed experimental layout is shown in Supplementary Fig.~S2 and described in Methods C. Photon pairs are generated in a Type-I nonlinear BBO crystal, where they exhibit transverse position correlations. The three-SLM system is placed in the far field of the source, where the photons are spatially anticorrelated. Each SLM acts as a spatially varying anisotropic optical element with patterned birefringence and a fixed extraordinary axis orientation. The SLM planes are imaged onto one another, such that their combined action can be described by $\mathcal{U}_t(q)=S_3(q)S_2(q)S_1(q)$, where the transverse coordinate in the SLM plane corresponds to the quasi-momentum $q$, and each $S_j(q)$ is a $2\times2$ unitary matrix acting on the polarization of light. The three elements allow us to implement arbitrary local polarization transformations, specified by three Euler angles~\cite{ammendola2025compactprogrammablelargescaleoptical}. As $\mathcal{U}_t(q)$ is set to be periodic in $q$ (with period $\Lambda$), the dynamics in the Fourier space is in a lattice with spacing proportional to $1/\Lambda$.  In the presence of an external driving field, the evolution over $t$ steps is implemented through the ordered product $\mathcal{U}_t(q)=\prod_{t'}\mathcal{U}(q+\omega_B t')$, where $\mathcal{U}(q)$ is the single-particle Bloch unitary encoding the energy dispersion and eigenstate structure (see Methods A). 

The joint position distribution of the photon pairs is measured in the focal plane of a lens placed after the three-SLM system. A time-stamping camera (Tpx3Cam) records spatially resolved coincidences, from which we reconstruct the joint spatial intensity (JSI), $P(x_i,x_s)=|\psi(x_i,x_s)|^2$~\cite{nomerotski2023intensified,vidyapin2023characterisation}. The measurement is repeated for each evolution step by updating the phase patterns displayed on the LC-SLMs. This setup naturally encodes a two band system, however, the single-band case can be easily realized by posing $S_2(q)=S_1(q)=I$ and $S_3(q,t)=\exp(i \sum_{t'=0}^{t-1} E(q+\omega_B t') )\ket{H}\bra{H}+\ket{V}\bra{V}$, with $H,V$, denoting horizontal and vertical polarization, respectively, and preparing  horizontally polarized input photons. Figure~\ref{fig:expcosq}B compares the evolution of an initially localized single-particle state with that of the relative-coordinate distribution of the entangled photon pairs, $P(x_-)=\sum_{x_+}P(x_-,x_+)$. The single-particle evolution is measured independently by sending light from a diode laser through the same optical system and recording its intensity distribution. While the single-particle state refocuses after 40 steps, the relative-coordinate distribution exhibits an additional revival at approximately 20 steps, in agreement with the predictions of the two-particle ray picture. This example is based on the dispersion $E(q)=\cos(q)$.

Figure~\ref{fig:expcosq}C shows the measured joint position distributions at different evolution times. The photons are initially strongly correlated in position ($x_i\approx x_s$). The distribution spreads during the evolution and refocuses along the diagonal at both $t=\tau_B/2=20$ and $t=\tau_B=40$, although the single-particle reference remains spatially delocalized at the former. Deviations from the theoretical distributions (Fig.~\ref{fig:caustics}E) can be attributed in part to aberrations in the pump beam profile, as discussed in Methods D and Supplementary Fig.~S3. Figure~\ref{fig:expcosq}D shows the evolution of the inverse correlation strength $1/\xi(t)$ and its comparison with the theoretical predictions. We also evaluate the correlation parameter $V=\sum_{i,j}(\sqrt{P_{ii}P_{jj}}-P_{ij})$, where $P_{ij}:=P(x^{(i)},x^{(j)})$ and $x^{(i)}$ denotes the position of the $i$-th pixel. Both quantities exhibit the intermediate-time revival predicted by our model. In the following section, we make use of the coupling between the spatial and polarization degrees of freedom to investigate composite lattices, where relative band occupancy and interband transitions affect the correlation dynamics.

\section{Composite lattices: band occupancy and interband transitions}
\label{sec:II}
\begin{figure*}[!tp]
    \centering
    \includegraphics[width=\textwidth]{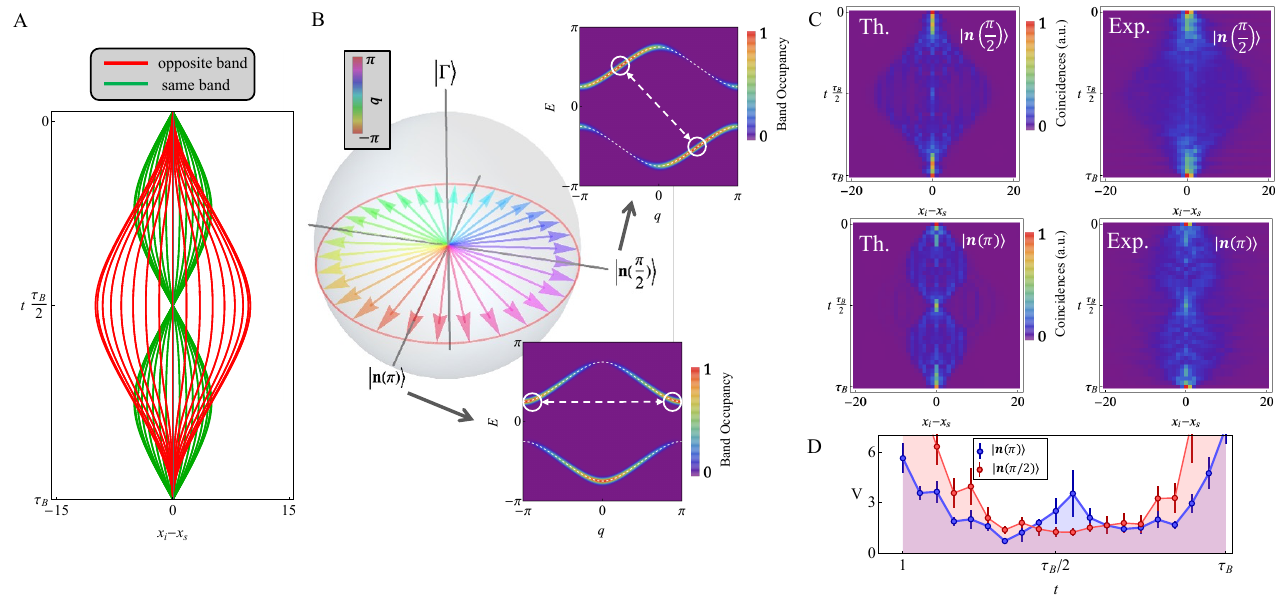}
    \caption{\textbf{Correlation revivals of entangled particles in a two-band lattice.}
    \textbf{A-} Two-particle ray bundles for particles occupying the same (green) or opposite (red) energy bands. An intermediate-time revival occurs when the two particles occupy the same band, whereas it is absent when they occupy opposite bands.
    \textbf{B-} The relative band occupancy in our experiment is controlled through the initial polarization state of the photon pairs. The eigenstates $\ket{\mathbf{n}(q)}$ are represented by unit vectors on the Bloch sphere, with the color indicating the corresponding quasi-momentum $q$. The insets illustrate the band occupancy for the initial polarization states $\ket{\mathbf{n}(\pi)}$ and $\ket{\mathbf{n}(\pi/2)}$, which favor particles occupying the same and opposite energy bands, respectively.
    \textbf{C-} Evolution of the relative-coordinate distribution for the two initial polarization states shown in B. For $\ket{\mathbf{n}(\pi/2)}$, the intermediate-time revival is strongly suppressed, whereas for $\ket{\mathbf{n}(\pi)}$, a revival similar to that observed in the single-band model is recovered. The experimental distributions are compared with theoretical predictions. Deviations from the theory are attributed primarily to the assumptions used to model the input biphoton wavefunction (Methods D).
    \textbf{D-} Experimentally measured correlation parameter $V$ for the two initial polarization states.
    All results correspond to a Bloch period of $\tau_B=40$ steps.}
    \label{fig:multiband}
\end{figure*}

In composite lattices with multiple energy bands, one must consider contributions in which the two particles occupy the same or different bands. In the adiabatic regime, the relative coordinate evolves according to the group velocities in the respective occupied bands,
\begin{equation}
    x_{-,ab}(q,t):=
    \int_0^t
    \left\{
    v_a(q+\omega_B t')-v_b(-q+\omega_B t')
    \right\}dt',
    \label{eq:GVsum}
\end{equation}
where $a$ and $b$ are band indices (see Methods A). For particles occupying the same energy band, Eq.~\eqref{eq:GVsum} reduces to Eq.~\eqref{eq:GVdiff}, and intermediate-time revivals occur at $t=\tau_B/2$ for even dispersion relations. In the two-band model implemented in our experiment, $v_a(q)=-v_b(q)$ for $a\neq b$. The corresponding two-particle ray bundles are shown in Fig.~\ref{fig:multiband}A, where the green and red curves represent trajectories of particles occupying the same and opposite bands, respectively. For particles occupying opposite bands, the intermediate-time revival is absent, and the relative coordinate refocuses only at the conventional Bloch period.

Whether the dynamics is dominated by contributions from particles occupying the same or different bands depends on their initial internal state, or, equivalently, their initial distribution in the sublattice space. Consider a composite lattice with two atoms per unit cell, described in the absence of the driving field by the Bloch Hamiltonian $H(q)=E(q)\mathbf{n}(q)\cdot\boldsymbol{\sigma}$, where $\boldsymbol{\sigma}=(\sigma_1,\sigma_2,\sigma_3)$ is the vector of Pauli matrices acting on the two-dimensional sublattice space, which we experimentally encode in the polarization of light. The energy eigenvalues are $\pm E(q)$, and the corresponding eigenstates are $\ket{\pm\mathbf{n}(q)}\otimes\ket{q}$, where the unit vector $\mathbf{n}(q)$ represents the upper-band eigenstate on the Bloch sphere. For a particle prepared in a momentum-independent internal state $\ket{\phi}$, the upper-band occupancy at quasi-momentum $q$ is $p_c(q)=\abs{\braket{\phi}{\mathbf{n}(q)}}^2$, while the lower-band occupancy is $p_v(q)=1-p_c(q)$, where $c$ and $v$ denote the conduction and valence bands, respectively. The probability that two momentum-anticorrelated particles prepared in the same internal state occupy the same band is therefore $p_c(q)p_c(-q)+p_v(q)p_v(-q)$, while the complementary probability corresponds to particles occupying opposite bands. The model considered here is gapped, and interband transitions are negligible for sufficiently weak driving fields~\cite{d2021bloch}. The strength of the intermediate-time revival can thus be controlled through the initial internal state of the particles.

We implement a one-dimensional quantum-walk protocol featuring sublattice symmetry~\cite{cardano2017detection}, for which the eigenstates lie on the equatorial plane of the Bloch sphere. Figure~\ref{fig:multiband}B shows the eigenstates as a function of quasi-momentum and the corresponding band occupancies for two initial polarization states, $\ket{\phi}=\ket{\mathbf{n}(\pi)}$ and $\ket{\phi}=\ket{\mathbf{n}(\pi/2)}$. For $\ket{\mathbf{n}(\pi)}$, the band occupancy is symmetric about $q=0$, such that $p_{c,v}(q)=p_{c,v}(-q)$. Since the photons are initially anticorrelated in momentum, they preferentially occupy the same energy band. Conversely, for $\ket{\mathbf{n}(\pi/2)}$, the band occupancies satisfy $p_{c,v}(q)=p_{v,c}(-q)$, favoring particles occupying opposite energy bands. The experiment is performed using the one-dimensional quantum-walk model described in Refs.~\cite{d2021bloch,ammendola2025compactprogrammablelargescaleoptical}. While the input photons are always horizontally polarized ($\ket{H}$), a unitary rotation of the implemented protocol allows us to realize the two initial internal states \cite{ammendola2025compactprogrammablelargescaleoptical}. Figure~\ref{fig:multiband}C compares the measured evolution of the relative-coordinate distributions for these states with the theoretical predictions. The corresponding evolution of the correlation parameter $V$, shown in Fig.~\ref{fig:multiband}D, reveals a pronounced intermediate-time revival for $\ket{\mathbf{n}(\pi)}$, while the revival is strongly suppressed for $\ket{\mathbf{n}(\pi/2)}$.

%%%%%%
\subsection{Correlation revivals induced by Landau-Zener transitions}
\begin{figure}[!htbp]
    \centering
    \includegraphics[width=\columnwidth]{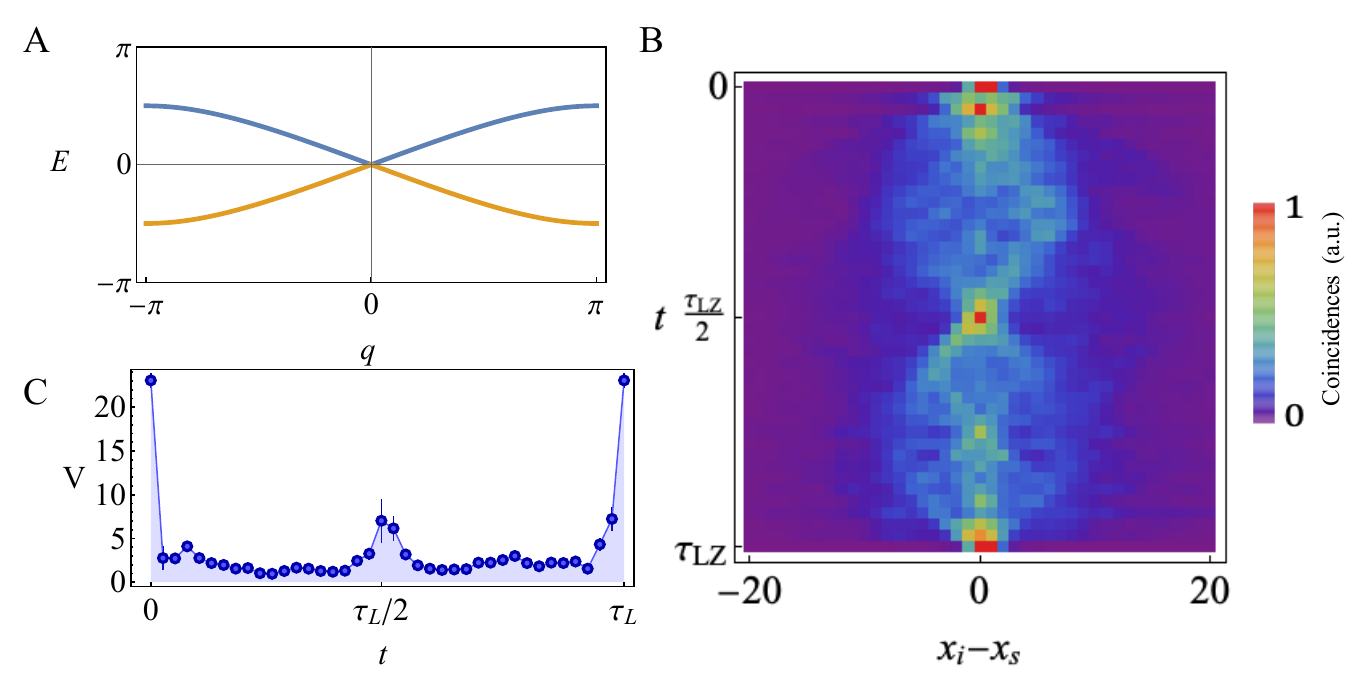}
    \caption{\textbf{Correlation revivals induced by single-pass Landau-Zener transitions.}
    \textbf{A-} Energy band structure of the gapless model used to investigate Landau-Zener transitions.
    \textbf{B-} Experimentally measured evolution of the relative-coordinate distribution of entangled particle pairs. While single-particle refocusing occurs at $\tau_{\mathrm{LZ}}=2\tau_B$, an intermediate correlation revival occurs at $t=\tau_{\mathrm{LZ}}/2=\tau_B$.
    \textbf{C-} Evolution of the correlation parameter $V$, showing the intermediate-time revival.
    The full evolution comprises 40 time steps, with a synthetic DC field of $\omega_B=\pi/10$, twice that used in the preceding experiments.}
    \label{fig:LZ}
\end{figure}

The description developed so far assumes adiabatic evolution, where interband transitions are negligible. This approximation breaks down in systems with sufficiently small energy gaps, particularly when the eigenstates vary rapidly with quasi-momentum near the gap minimum. We consider the limiting case of a gapless spectrum with a locally linear dispersion at a Dirac point $q^*$ (Fig.~\ref{fig:LZ}A). In the model considered here, a wavepacket crossing the Dirac point undergoes a Landau-Zener (LZ) transition between the two bands with unit probability. Neglecting interband transitions away from the Dirac point (adiabatic passage approximation~\cite{shevchenko2010landau}), we can extend the two-particle ray description by accounting for the change in group velocity as each particle crosses $q^*$. For a wavepacket initialized at quasi-momentum $\pm q$, the crossing occurs at $t^*=(q^*\mp q+2\pi m)/\omega_B$, where the integer $m$ is chosen such that $t^*$ corresponds to the relevant crossing time. At each crossing, the group velocity $v_a(\pm q+\omega_B t)$ is replaced by $v_{b}(\pm q+\omega_B t)$, where $a$ and $b$ denote the occupied bands before and after the transition, respectively. For the two-band model implemented in our experiment, these transitions can be accounted for in Eq.~\eqref{eq:GVsum} by replacing $v(q(t))$ with $-v(q(t))$ whenever $(4k+1)\pi<q(t)<(4k+3)\pi$, with $k=0,1,\ldots$.

For this gapless model, both the single-particle and two-particle correlation-revival periods are doubled relative to the gapped case, such that the single-particle recurrence period becomes $\tau_{\mathrm{LZ}}:=2\tau_B$. The individual particles must traverse the Brillouin zone twice to return to their original energy bands and recover their initial states~\cite{shevchenko2010landau}. In contrast, the spatial correlations between the particles are restored after a single traversal, at $t=\tau_{\mathrm{LZ}}/2=\tau_B$. Figure~\ref{fig:LZ}B shows the experimentally measured evolution of the relative-coordinate distribution, while Fig.~\ref{fig:LZ}C shows the corresponding evolution of the correlation parameter $V$. As in the single-band case, the spatial correlations are restored at half the single-particle recurrence period. For finite energy gaps and driving fields for which LZ transitions are appreciable, the correlation dynamics is expected to involve competing Bloch and Landau-Zener oscillation pathways~\cite{d2021bloch}.
%%%
%%%

%%%%%%%
\section{Discussion}\label{sec:III}
We have demonstrated that spatially entangled particles undergoing Bloch oscillations in a periodic lattice exhibit correlation revivals at intermediate times relative to the single-particle Bloch period $\tau_B$. Although the particles evolve independently, their initial spatial correlations are restored at $\tau_B/2$ for symmetric single-band dispersions. This intermediate revival originates from the coherence of the initial two-particle state and can be understood through the focusing of two-particle ray bundles in the relative coordinate. The ray picture also describes the correlation dynamics in composite lattices, where the strength of the intermediate revival depends on the relative band occupancy and can be controlled through the initial internal state of the particles.We stress the fact that the $\tau_B$ revival in the opposite band case has a completely different origin than the $\tau_B$ revival in the same band case. 

In the gapless model investigated here, Landau-Zener transitions double both the single-particle recurrence and correlation-revival periods, preserving the factor-of-two separation between them for particles initially occupying the same energy band. The correlation-revival time can also be modified by introducing a global momentum shift in the initial two-particle wavefunction (Methods B).

Although demonstrated using entangled photons propagating in free space, the predicted correlation dynamics could also be observed in waveguide arrays, photonic crystals, and quantum simulators based on atoms, ions or condensates. In solid-state systems, our theory predicts intermediate-time correlation revivals for electrons originating from Cooper pairs injected into a low-dimensional semiconductor~\cite{S-MOS2contacts}, such as a semiconducting carbon nanotube~\cite{PhysRevLetters89.037901,PhysRevLetters104.026801} or a lattice described by the Su--Schrieffer--Heeger model~\cite{SSH}. A Cooper pair with zero total quasi-momentum can be described by $\ket{\Psi_{\mathrm{CP}}}\propto\sum_q f(q)\hat{c}_{q,\uparrow}^{\dagger}\hat{c}_{-q,\downarrow}^{\dagger}\ket{0}$, which has the same momentum-anticorrelated structure as the biphoton state considered here. Since the phase cancellation in Eq.~\eqref{eq:halfperiodphase} is independent of the envelope $f(q)$, the initial relative-coordinate distribution is recovered at $\tau_B/2$, irrespective of the spatial extent of the pair, provided that the electrons propagate independently in the same energy band with an even dispersion relation. The observation of these revivals requires the preservation of the initial two-electron coherence during injection and subsequent propagation under a static electric field. A nonzero total quasi-momentum can modify the intermediate revival time, as discussed in the Methods B. For spin-singlet Cooper pairs propagating in a spin-independent lattice potential, fermionic antisymmetry is accounted for by the spin degree of freedom and does not modify the spatial revival condition. Although we have restricted our analysis to two non-interacting particles, similar correlation dynamics may occur in many-body systems exhibiting pairwise momentum correlations, such as the BCS ground state~\cite{BCS}. How interparticle interactions affect the revival conditions remains an open question~\cite{alcala2022high}.

The distinct recurrence times of spatial correlations and individual particle distributions could be exploited to probe non-classical correlations in quantum materials or to develop metrological schemes based on the evolution of spatial correlations~\cite{LyonsPRA2016,LZ_metrology}. While we have considered one-dimensional unitary dynamics, the two-particle ray picture can be extended to non-Hermitian systems~\cite{longhi2022non}, AC driving fields~\cite{wang2023photonic}, higher-dimensional lattices~\cite{ammendola2025compactprogrammablelargescaleoptical}, and cyclic lattices~\cite{derrico2026cyclic}. In two-dimensional lattices, the semiclassical velocity within band $b$ includes an anomalous contribution associated with the Berry curvature, $\dot{\mathbf{r}}_b=\nabla_{\mathbf{q}}E_b(\mathbf{q})-\dot{\mathbf{q}}\times\boldsymbol{\Omega}_b(\mathbf{q})$~\cite{d2020two}. For two particles occupying bands $a$ and $b$ and subjected to the same external field, the relative velocity thus contains a geometric contribution $-\dot{\mathbf{q}}\times[\boldsymbol{\Omega}_a(\mathbf{q}_i)-\boldsymbol{\Omega}_b(\mathbf{q}_s)]$. Even when the relative displacement arising from the energy dispersion vanishes, the geometric contribution need not vanish. The Berry curvature can therefore modify the focusing conditions of the two-particle ray bundles, potentially giving rise to caustics in the spatial correlation distribution. Measurements of these correlations could provide a means of probing the quantum geometry of energy bands.

%\bibliography{bibliography-doi.bib}

\vspace{1 EM}

\section{Methods}

\subsection{A. Theory based on unitary evolution}
We consider a two-band unitary process on an infinite lattice, which, in the absence of an external force, can be decomposed as
\begin{align}
    \hat{U}(t)
    &=\int_{-\pi}^{\pi}
    \mathcal{U}^{t}(q)\otimes\ket{q}\bra{q}
    \frac{dq}{2\pi},\cr
    \mathcal{U}^{t}(q)
    &=\sum_b e^{-iE_b(q)t}
    \ket{u_b(q)}\bra{u_b(q)},
\end{align}
where $\ket{u_b(q)}$ denotes the eigenstate associated with the internal degree of freedom, $E_b(q)$ is the corresponding eigenenergy (or quasienergy for discrete-time evolution), and $b$ is the band index. For two-band models, we use the indices $b=c,v$, where $c$ and $v$ conventionally denote the conduction and valence bands, respectively. An external field induces the momentum transformation $q\rightarrow q_t:=q+\omega_Bt$. In the discrete-time formulation, the evolution over $t$ steps is described by the ordered product
\begin{equation}
    \mathcal{U}(q,t)=
    \overleftarrow{\prod_{j=0}^{t-1}}
    \mathcal{U}(q+j\omega_B),
    \label{eq:orderedunitary}
\end{equation}
where operators corresponding to later steps act from the left. Here, we use the initial point of each momentum interval to define the discrete evolution; other sampling conventions are discussed below. In the accelerated momentum frame, the evolution of two non-interacting particles is described by
\begin{align}
    \hat{U}_{\mathrm{TOT}}(t)
    &=\hat{U}(t)\otimes\hat{U}(t)\cr
    &=\iint
    \left[
    \mathcal{U}(q_i,t)\otimes
    \mathcal{U}(q_s,t)
    \right]\cr
    &\quad\times
    \ket{q_i,q_s}\bra{q_i,q_s}
    \frac{dq_i\,dq_s}{(2\pi)^2}.
\end{align}
We consider an input state exhibiting perfect momentum anticorrelations,
\begin{equation}
    \ket{\psi_0}=
    \int_{-\pi}^{\pi}
    \Phi(q)\ket{\phi,\phi}\otimes
    \ket{q,-q}\frac{dq}{2\pi},
\end{equation}
where both particles are prepared in the same internal state $\ket{\phi}$, as in our experiment, and $\Phi(q)$ is an envelope function extending across the BZ. A constant $\Phi(q)$ corresponds to the ideal limit of perfect position correlations. This state can be understood as the limit of a normalized state on a finite lattice.

For a sufficiently weak driving field and a finite energy gap, $\Delta E(q)=E_c(q)-E_v(q)>0$, interband transitions are negligible. In discrete evolution, the adiabatic approximation requires that $|\braket{u_{b'}(q_j)}{u_b(q_{j-1})}|\approx\delta_{b',b}$, with the accumulated interband transition amplitude remaining small. The evolution operator can then be decomposed as
\begin{align}
    \mathcal{U}(q,t)&=\sum_b U_b(q,t)+U_{\mathrm{LZ}}(q,t),\cr
    U_b(q,t)&=
    e^{i[\gamma_b(q,t)+g_b(q,t)]}
    \ket{u_b(q_{t-1})}\bra{u_b(q)},
    \label{eq:singleparticle unitary}
\end{align}
where $U_{\mathrm{LZ}}$ contains contributions associated with interband transitions, $\gamma_b(q,t)=-\sum_{j=0}^{t-1}E_b(q_j)$ is the dynamical phase, and the quantum-geometric contribution is given by $e^{ig_b(q,t)}:=\prod_{j=1}^{t-1}\braket{u_b(q_j)}{u_b(q_{j-1})}$. The latter may have a modulus smaller than unity for finite momentum increments. In the continuous adiabatic limit, $g_b(q,t)$ converges to the geometric phase $g_b(q,t)=\int_q^{q_t}A_b(k)dk$, where $A_b(q)=i\braket{u_b(q)}{\partial_q u_b(q)}$ is the Berry connection. Over a complete traversal of the BZ, the geometric phase corresponds to the Zak phase~\cite{ryb2004combinatorial}. In the following, we first consider the continuous adiabatic limit to obtain the semiclassical trajectories.

We are interested in the evolution of the relative coordinate, represented in momentum space by the operator $\hat{x}_-=i(\partial_{q_i}-\partial_{q_s})$. For a wavepacket narrowly peaked around an initial quasi-momentum $q$, occupying band $b$, its displacement can be obtained from Eq.~\eqref{eq:singleparticle unitary} in the continuous limit as
\begin{align}
    x_b(q,t)-x_b(q,0)
    =&-\partial_q[\gamma_b(q,t)+g_b(q,t)]
    \cr
    &+A_b(q_t)-A_b(q).
\end{align}
Since $\partial_q g_b(q,t)=A_b(q_t)-A_b(q)$, the geometric contribution cancels the Berry-connection terms associated with the initial and final eigenstates. The displacement is therefore determined by the dynamical phase,
\begin{align}
    x_b(q,t)-x_b(q,0)
    &=-\partial_q\gamma_b(q,t)\cr
    &=\int_0^t v_b(q+\omega_Bt')dt',
    \label{eq:xibb_final}
\end{align}
where $v_b(q)=\partial_qE_b(q)$ is the group velocity. This result describes the displacement of a wave packet within a single energy band. For an initial internal state that is a coherent superposition of different band eigenstates, additional terms proportional to $\braket{u_b(q_t)}{\partial_q u_{b'}(q_t)}$, with $b\neq b'$, can contribute to the position expectation value. To develop our semiclassical description, we neglect these terms, which are of the same order as the $U_{LZ}$ contributions. %These terms describe interband coherence and need not vanish in the absence of interband transitions. We neglect them in the semiclassical ray description, which accounts for the band-resolved group velocities, while retaining the full coherent evolution in the quantum description.

To extend this description to particle pairs, we decompose their initial internal state as $\ket{\phi,\phi}=\sum_{a,b}\phi_a(q_i)\phi_b(q_s)\ket{u_a(q_i),u_b(q_s)}$, where $\phi_b(q):=\braket{u_b(q)}{\phi}$. In the adiabatic regime, each pair of bands $(a,b)$ defines a family of two-particle trajectories with probability weight $w_{ab}(q_i,q_s)=p_a(q_i)p_b(q_s)$, where $p_b(q)=|\phi_b(q)|^2$. For identical initial mean positions, the relative coordinate associated with each pair of bands is
\begin{align}
    x_{-,ab}(q_i,q_s,t)
    =\int_0^t
    \left[
    v_a(q_i+\omega_Bt')
    -v_b(q_s+\omega_Bt')
    \right]dt'.
    \label{eq:bandresolvedtrajectory}
\end{align}
For momentum-anticorrelated particles, $q_i=q$ and $q_s=-q$, this expression reduces to Eq.~\eqref{eq:GVsum}. The weighted mean relative displacement at a given pair of initial momenta is
\begin{align}
    \overline{x_-}(q_i,q_s,t)
    =&\sum_{a,b}
    w_{ab}(q_i,q_s)x_{-,ab}(q_i,q_s,t)\cr
    =&\sum_b\int_0^t
    \left[
    p_b(q_i)v_b(q_i+\omega_Bt')
    \right.\cr
    &\left.\qquad
    -p_b(q_s)v_b(q_s+\omega_Bt')
    \right]dt'.
    \label{eq: GVDgeneralized}
\end{align}
A vanishing mean relative displacement does not necessarily imply the refocusing of the two-particle ray bundle. The relevant quantity is the spread of the band-resolved trajectories. For a normalized momentum envelope, the variance associated with the ray bundle is
\begin{align}
    (\Delta x_-)_{\mathrm{ray}}^2
    =&\int_{-\pi}^{\pi}\frac{dq}{2\pi}
    |\Phi(q)|^2
    \sum_{a,b}w_{ab}(q,-q)
    x_{-,ab}^2(q,-q,t)\cr
    &-\langle x_-\rangle_{\mathrm{ray}}^2,
    \label{eq:rayvariance}
\end{align}
where $\langle x_-\rangle_{\mathrm{ray}}
=\int_{-\pi}^{\pi}|\Phi(q)|^2
\overline{x_-}(q,-q,t)dq/(2\pi)$.
This expression characterizes the spread of the semiclassical trajectories; the full quantum distribution also depends on the initial correlation width and the coherence between the different band contributions.

For even energy dispersions, $E_b(q)=E_b(-q)$, particles occupying the same band satisfy $x_{-,bb}(q,-q,\tau_B/2)=0$ for all $q$, as discussed in the main text. In contrast, for particles occupying opposite bands in a two-band system with $E_c(q)=-E_v(q)=E(q)$, we obtain $x_{-,cv}(q,-q,\tau_B/2)=2[E(q+\pi)-E(q)]/\omega_B$, which is generally nonzero. The probability of the two particles occupying the same band is $p_{\mathrm{same}}(q)=p_c(q)p_c(-q)+p_v(q)p_v(-q)$. For symmetric band occupancies, $p_c(q)=p_c(-q)$, this probability becomes $p_c^2(q)+[1-p_c(q)]^2$, whereas for complementary band occupancies, $p_c(q)=p_v(-q)$, it becomes $2p_c(q)[1-p_c(q)]$. Consequently, the former condition favors the trajectories exhibiting intermediate-time refocusing, while the latter favors trajectories for which this refocusing is absent. This explains the dependence of the intermediate correlation revival on the initial polarization observed in Fig.~\ref{fig:multiband}.

The full quantum evolution, including the coherence between the different band contributions and possible interband transitions, is obtained directly from the ordered product in Eq.~\eqref{eq:orderedunitary}. For the ideal momentum-anticorrelated input state, the relative-coordinate distribution can be written as
\begin{equation}
    P(x_-,t)=
    \left\|
    \int_{-\pi}^{\pi}\frac{dq}{2\pi}
    e^{iqx_-}\Phi(q)
    \left[
    \mathcal{U}(q,t)\ket{\phi}
    \otimes
    \mathcal{U}(-q,t)\ket{\phi}
    \right]
    \right\|^2,
    \label{eq:fullquantumrelative}
\end{equation}
where the norm includes all final internal-state components. The common momentum translation induced by the driving field introduces a position-dependent phase that does not affect the measured spatial probability distribution. Equation~\eqref{eq:fullquantumrelative} retains the coherent amplitudes of all band contributions and is not restricted to the adiabatic regime.

In discrete-time evolution, the accumulated dynamical phase depends on the momentum-sampling convention. For a single-band dispersion and a Bloch period of $N=2\pi/\omega_B$ steps, with $N$ even, the two-particle dynamical phase after $N/2$ steps is
\begin{equation}
    \Phi_{\mathrm{dyn}}(q)=
    -\sum_{j=0}^{N/2-1}
    \left[
    E(q+j\omega_B)+E(-q+j\omega_B)
    \right].
\end{equation}
Unlike the continuous-time expression in Eq.~\eqref{eq:halfperiodphase}, this sum is not generally independent of $q$. For instance, for $E(q)=\cos(q)$, the above sampling convention gives $\Phi_{\mathrm{dyn}}(q)=-2\cos(q)$. If the dispersion is instead sampled at the midpoints of the momentum intervals, $q_j=q+(j+1/2)\omega_B$, the corresponding two-particle phase vanishes at $t=N/2$ for this dispersion. Thus, while the continuous description predicts exact half-period refocusing for any even dispersion, the discrete evolution must account for the momentum sampling used to construct the evolution operator.

\subsubsection{Theory of biphoton Landau-Zener transitions}
The adiabatic--impulse model provides a framework for describing repeated Landau--Zener--St\"uckelberg--Majorana (LZSM) transitions~\citep{DamskiZurek2006,shevchenko2010landau}. In this model, the evolution is assumed to be adiabatic away from the minimum-gap points, whereas interband transitions near these points are treated as instantaneous. In the ideal gap-closing limit considered here, each passage through a gap-closing momentum $q^*$ exchanges the occupied band, $\ket{u_v}\leftrightarrow\ket{u_c}$. We consider a two-band system with a single gap-closing point per BZ. For a particle $\mu=i,s$ initialized at quasi-momentum $q_\mu$, the crossing times are $t_{\mu,m}^*=(q^*-q_\mu+2\pi m)/\omega_B$, where $m\in\mathbb{Z}$ is chosen such that $t_{\mu,m}^*>0$. We denote by $M_\mu(t)$ the number of crossings occurring before or at time $t$. A particle initially occupying band $b$ occupies band $b(r)=b$ after an even number $r$ of crossings and band $b(r)=\bar{b}\neq b$ after an odd number.

Within the adiabatic--impulse ray approximation, the displacement of a particle is obtained by integrating the group velocity along the successive adiabatic segments. Denoting the endpoints of these segments by $k_{\mu,r}$, with $k_{\mu,0}=q_\mu$, $k_{\mu,M_\mu(t)+1}=q_{\mu,t}$, and the intermediate endpoints corresponding to the crossed gap-closing momenta, we obtain
\begin{align}
    \Delta x_{\mu,b}(t)
    =&\frac{1}{\omega_B}
    \sum_{r=0}^{M_\mu(t)}
    \left[
    E_{b(r)}(k_{\mu,r+1})
    -E_{b(r)}(k_{\mu,r})
    \right].
    \label{eq:LZsegmenteddisplacement}
\end{align}
Since the two energy bands are degenerate at each crossing, the energy contributions from adjacent segments cancel at their common endpoints. Equation~\eqref{eq:LZsegmenteddisplacement} therefore reduces to
\begin{equation}
    \Delta x_{\mu,b}(t)=
    \frac{
    E_{b(M_\mu(t))}(q_{\mu,t})
    -E_b(q_\mu)
    }{\omega_B}.
    \label{eq:LZdisplacement}
\end{equation}
After one Bloch period, each particle has crossed the gap-closing point once and occupies the opposite energy band. For the two-band model considered here, $E_{\bar b}(q)=-E_b(q)$, and Eq.~\eqref{eq:LZdisplacement} gives
\begin{equation}
    \Delta x_{\mu,b}(\tau_B)
    =-\frac{2E_b(q_\mu)}{\omega_B}.
    \label{eq:LZsingleperiod}
\end{equation}
Hence, the single-particle ray bundle does not generally refocus after one Bloch period. After a second traversal of the BZ, the particle returns to its original energy band and $\Delta x_{\mu,b}(2\tau_B)=0$ for all $q_\mu$. The single-particle refocusing period is therefore $\tau_{\mathrm{LZ}}=2\tau_B$ within this approximation.

We now extend this description to momentum-anticorrelated particle pairs, for which $q_i=q$ and $q_s=-q$. For particles initially occupying bands $a$ and $b$, respectively, the relative displacement after one Bloch period is
\begin{align}
    x_{-,ab}(q,\tau_B)
    &=\Delta x_{i,a}(\tau_B)
    -\Delta x_{s,b}(\tau_B)\cr
    &=-\frac{2}{\omega_B}
    [E_a(q)-E_b(-q)].
    \label{eq:LZrelative}
\end{align}
For particles initially occupying the same energy band, the symmetry $E_b(q)=E_b(-q)$ gives $x_{-,bb}(q,\tau_B)=0$ for all $q$. The relative-coordinate ray bundle thus refocuses after a single traversal of the BZ, although the individual particles have not yet returned to their initial energy bands. For particles initially occupying opposite bands, the relative displacement is generally nonzero. As in the fully adiabatic regime, the strength of the intermediate revival depends on the relative band occupancy. The characteristic correlation-revival time for the same-band contribution is therefore $\tau_{\mathrm{LZ}}/2=\tau_B$, while single-particle refocusing occurs at $\tau_{\mathrm{LZ}}=2\tau_B$. The full quantum evolution additionally accounts for the coherence between the different band contributions and phases acquired during the interband transitions.

\subsection{B. Global momentum shift}
The correlation-revival time can be modified by introducing a wavefront tilt in the initial biphoton wavefunction, such that the centroid of the two-particle momentum distribution is displaced by $q_0$ with respect to the symmetry point of the energy dispersion. The corresponding wavefunction is $\psi(q_i,q_s)\propto\delta(q_i+q_s-2q_0)$, with the initial quasi-momenta given by $q_i=q_0+q$ and $q_s=q_0-q$. By substituting these momenta into Eq.~\eqref{eq:GVdiff}, we find that, for an even dispersion containing only odd-order Fourier harmonics ($h=1,3,\ldots$), the same-band revival occurs at $\tau(q_0)=(\pi-2q_0)/\omega_B$, modulo $\tau_B$. When the dispersion also contains even-order harmonics, this revival is generally partial. In a two-band system with $E_c(q)=-E_v(q)$, particles occupying opposite bands can also exhibit an intermediate-time revival, occurring at $\tau_{v,c}(q_0)=(2\pi-2q_0)/\omega_B$, modulo $\tau_B$. Thus, at $q_0=\pi/2$, the roles of the same-band and opposite-band contributions are exchanged: the former refocuses at the conventional Bloch period, whereas the latter refocuses at half this period.

In our experiment, the global momentum shift $q_0$ is controlled by shifting the phase masks displayed on the SLMs. Supplementary Fig. S4 shows the results for three global momentum shifts: $q_0=0$, $\pi/4$, and $\pi/2$. The initial polarization state of the photons is kept fixed at $\ket{\phi}=\ket{\mathbf{n}(\pi)}$. For $q_0=0$, the photons preferentially occupy the same energy band (Fig.~\ref{fig:multiband}B), and a pronounced intermediate-time revival is observed (Supplementary Fig. S4 A). Introducing a global momentum shift modifies both the revival times and the relative band occupancy, despite the initial polarization remaining unchanged. For $q_0=\pi/4$, the same-band and opposite-band contributions exhibit revivals at different times, as shown in Supplementary Fig. S4 B. Finally, for $q_0=\pi/2$, the photons preferentially occupy opposite energy bands, and the roles of the two band contributions are exchanged. The resulting correlation dynamics is qualitatively similar to that observed at $q_0=0$, although the intermediate-time revival now originates from particles occupying opposite energy bands (Supplementary Fig. S4 C).

These results allow us to understand and easily simulate the evolution of fully mixed states where the two particles are correlated in position but have no relationship between the different momenta. Such a state can be built from a mixture of states of the form $\ket{\psi_{q_0}}\propto\int \ket{q,-q+2q_0} dq$. From the orthogonality $\braket{\psi_{q_0}}{\psi_{q_1}}\propto \delta(q_1-q_0)$ follows that the state $\hat{\varrho}:=\int \ket{\psi_{q_0}}\bra{\psi_{q_0}}dq_0$ is completely mixed and in the position basis reads $\hat{\varrho}=\int \ket{x,x}\bra{x,x}dx$. Fig. \ref{fig:caustics} E was obtained from the incoherent sum of the probability distributions obtained from 40 different initial states with $q_0=(\pi/40)k-\pi$ and $k=1,\ldots, 40$. The peak at $x_i=x_s$ arises from the sum of distributions which, for each $q_0$ show revivals at different intermediate times.

\subsection{C- Details of the experimental setup}
A detailed schematic of the experimental setup is shown in Supplementary Fig.~S2. A pulsed Ti:Sapphire laser operating at 810~nm (pulse duration: 120~fs, repetition rate: 1~GHz, average power: 2~W) is frequency-doubled through second-harmonic generation (SHG), producing 405~nm light with an average power of 200~mW. The frequency-doubled beam pumps a type-I BBO crystal, generating photon pairs entangled in the spatial and temporal degrees of freedom through spontaneous parametric down-conversion (SPDC). The far field of the crystal is imaged onto a sequence of three liquid-crystal spatial light modulators (LC-SLMs), where the horizontally polarized photons exhibit strong transverse momentum anticorrelations. The three SLM planes are imaged onto one another using $4f$ systems. All three are Hamamatsu SLMs with $1272\times1024$ pixels, a pixel pitch of 12.5~$\mu$m, and a reflectivity exceeding 90\% per device.

After undergoing the unitary transformation implemented by the three SLMs, the photon pairs are probabilistically separated by a beam splitter. The two output ports are imaged onto different regions of a time-stamping camera (TPX3Cam)~\cite{nomerotski2023intensified,vidyapin2023characterisation}, allowing spatially resolved coincidence measurements. The imaging system maps the SLM plane onto its Fourier-conjugate plane at the camera, corresponding to the lattice space in our model. In the absence of an applied transformation, the camera plane is conjugate to the crystal plane, where the photons exhibit strong position correlations. Coincidence data were acquired for 2~min at each evolution step, although the evolution of the spatial correlations could be resolved with acquisition times as short as 0.5~s.

The phase masks corresponding to the unitary evolution operator are obtained using the method described in Ref.~\cite{ammendola2025compactprogrammablelargescaleoptical}. A momentum-dependent $\mathrm{SU}(2)$ operator can be expressed as
\begin{equation}
    \mathcal{U}(q)=
    \cos[e(q)]\sigma_0
    -i\sin[e(q)]\mathbf{m}(q)\cdot\bm{\sigma},
\end{equation}
where $e(q)$ is real, $\sigma_0$ is the identity matrix, and $\mathbf{m}(q)=(m_1,m_2,m_3)$ is a unit vector. The transformation associated with the three-SLM sequence, including a scalar phase correction, is written as
\begin{equation}
    \mathcal{S}(q)=
    e^{-i\delta_4(q)/2}
    S_0(\delta_3)S_{\pi/4}(\delta_2)S_0(\delta_1),
\end{equation}
where $S_0(\delta)=e^{i\delta}\ket{H}\bra{H}+\ket{V}\bra{V}$ and $S_{\pi/4}(\delta)=e^{i\delta}\ket{A}\bra{A}+\ket{D}\bra{D}$, with $H$, $V$, $A$, and $D$ denoting horizontal, vertical, antidiagonal, and diagonal polarization, respectively. The required phase retardances $\delta_j(q)$ can be obtained by equating $\mathcal{S}(q)$ with $\mathcal{U}(q)$~\cite{ammendola2025compactprogrammablelargescaleoptical,derrico2026cyclic}. In the $\{H,V\}$ basis, we write $\mathcal{U}(q)$ as
\begin{equation}
    \mathcal{U}(q)=
    \begin{pmatrix}
        a(q)&-b^*(q)\\
        b(q)&a^*(q)
    \end{pmatrix},
\end{equation}
where $|a(q)|^2+|b(q)|^2=1$. Defining $\alpha=\delta_2/2$, $\beta=(\delta_1+\delta_3)/2$, and $\gamma=(\delta_1-\delta_3)/2$, one obtains
\begin{align}
    \alpha(q)&=\operatorname{atan2}(|b(q)|,|a(q)|),\\
    \beta(q)&=\arg[a(q)],\\
    \gamma(q)&=\arg[ib(q)].
\end{align}
The corresponding phase retardances are $\delta_1=\beta+\gamma$, $\delta_2=2\alpha$, and $\delta_3=\beta-\gamma$, with $\delta_4=\delta_1+\delta_2+\delta_3$ accounting for the scalar phase accumulated through the three SLM transformations. At points where $a(q)$ or $b(q)$ vanishes, the corresponding undefined phase can be chosen freely without affecting the target unitary.

The quantum-walk protocols used to investigate composite lattices follow those introduced in Ref.~\cite{cardano2017detection}. The two quasienergy bands are given by $\pm E(q,\Delta)$, where
\begin{equation}
    E(q,\Delta)=
    \arccos\left[
    \frac{\cos(\Delta/2)-\sin(\Delta/2)\cos q}
    {\sqrt{2}}
    \right].
\end{equation}
The corresponding eigenstates are parametrized by the Bloch vector $\mathbf{n}(q,\Delta)$, with components
\begin{align}
    n_1(q,\Delta)&=
    -\frac{\cos(\Delta/2)+\sin(\Delta/2)\cos q}
    {\sqrt{2}\sin[E(q,\Delta)]},\\
    n_2(q,\Delta)&=
    -\frac{\sin(\Delta/2)\sin q}
    {\sqrt{2}\sin[E(q,\Delta)]},\\
    n_3(q,\Delta)&=n_2(q,\Delta).
\end{align}
The parameter $\Delta$ is set to $\pi$ for the gapped protocol (Fig.~\ref{fig:multiband}) and to $\pi/2$ for the gapless protocol (Fig.~\ref{fig:LZ}). At the band degeneracy, the individual band eigenstates are not uniquely defined, and the evolution operator is evaluated directly rather than through its eigenstate decomposition.

\subsection{D. Correlation asymmetry induced by pump aberrations}

The experimental joint position distributions exhibit an asymmetry at intermediate evolution steps, with the correlation width varying along the diagonal $x_i=x_s$. This behavior is not reproduced in simulations assuming an ideal double-Gaussian input wavefunction (Supplementary Fig.~S3B). The experimentally observed revival at $t=\tau_B/2$ is also broader than predicted by these simulations. Near the intermediate revival, the joint position distribution $P(x_i,x_s)$ exhibits a caustic-like pattern, with a narrow focus moving along the diagonal as the evolution time passes through $\tau_B/2$ (Supplementary Fig.~S3A). This behaviour can be understood as a dependence of the revival time on the position along the diagonal, arising from aberrations in the pump beam. The pump has an elliptical transverse profile and a small astigmatism, which may originate from transverse walk-off during SHG. The astigmatism introduces a phase factor $\exp(-i\eta q_xq_y)$, where $\eta$ characterizes the aberration strength. A slight rotation of the elliptical pump profile relative to the SLM phase masks also introduces a transverse-momentum-dependent shift of the biphoton momentum distribution, $q_0\approx-\alpha q_y$, where $\alpha$ is a signed parameter related to the relative rotation angle. As shown in the preceding theoretical treatment, a shift in $q_0$ changes the intermediate revival time. The astigmatism couples this momentum shift to the spatial coordinate, producing a focus that moves approximately linearly along the diagonal near $t=\tau_B/2$.

To reproduce the observed asymmetry, we model the effective biphoton wavefunction along the $x$ direction as a coherent superposition of contributions associated with different values of the transverse momentum $q_y$,
\begin{align}
    \psi(q_i,q_s)
    &\propto
    \operatorname{sinc}\left(
    \frac{|q_i-q_s|^2}{w_\phi^2}
    \right)
    \nonumber\\
    &\quad\times
    \int
    \exp\left[
    -\frac{(q_i+q_s+2\alpha q_y)^2}{w_\phi^2}
    \right]
    \nonumber\\
    &\quad\times
    \exp[-i\eta(q_i+q_s)q_y]\,dq_y.
    \label{eq:pumpaberrations}
\end{align}
The Gaussian term accounts for the rotation of the pump profile, while the last phase factor accounts for the astigmatism. Independent measurements of the pump wavefront yielded a Zernike coefficient of approximately $-0.47$ for the astigmatism. In the numerical simulations, the integral in Eq.~\eqref{eq:pumpaberrations} was approximated by a discrete sum over ten terms to reduce the computational time. The simulations reproduce the observed correlation asymmetry and the drift of the intermediate revival (Supplementary Figs.~S3C and S3D). The residual modulation along the diagonal in the simulated distributions arises from the discretization of the integral.

\vspace{1 EM}

\noindent\textbf{Author Contributions} A.D. conceived the idea and developed the theory, with contributions from F.N. A.D. conducted the simulations. N.D., with the help of M.G.A. and A.D., prepared the experimental setup. N.D., with the help of M.G.A., F. D.C. and D.D.H., prepared the phase masks for the SLMs configurations. N.D. collected the data. N.D. and A.D.  analyzed the data and prepared the first draft of the manuscript. F.C., A.J. and E.K. supervised the project. All authors contributed to the revision of the manuscript.

\vspace{1 EM} 

\noindent\textbf{Data availability}
\noindent
The data that support the findings of this study are available from the corresponding author upon reasonable request.
\vspace{1 EM}

\noindent\textbf{Code availability}
\noindent
The code used for the data analysis is available from the corresponding author upon reasonable request.

\vspace{1 EM}
\noindent\textbf{Acknowledgments}
\noindent This work was supported by Canada Research Chairs (CRC), NRC-uOttawa Joint Centre for Extreme Quantum Photonics (JCEP) via the High Throughput and Secure Networks Challenge Program at the National Research Council of Canada. A.N.J. acknowledges support from the Kennedy Chair in Physics.

\vspace{1 EM}
\noindent\textbf{Use of generative AI}
During the preparation of this manuscript, the authors used OpenAI to improve the clarity and organization of the text, assist in reviewing mathematical derivations, and identify potential inconsistencies in the theoretical presentation. The authors reviewed and revised the AI-assisted content and take full responsibility for the scientific accuracy, interpretation, and integrity of the manuscript.

\vspace{1 EM}
\noindent\textbf{Ethics declarations} Competing Interests. The authors declare no competing interests.

\vspace{1 EM}
\noindent\textbf{Corresponding authors}
Correspondence and requests for materials should be addressed to aderrico@uottawa.ca.
\clearpage
\onecolumngrid
\renewcommand{\figurename}{\textbf{Figure}}
\setcounter{figure}{0} \renewcommand{\thefigure}{\textbf{S{\arabic{figure}}}}
\renewcommand{\theHfigure}{S\arabic{figure}}
\setcounter{table}{0} \renewcommand{\thetable}{S\arabic{table}}
\setcounter{section}{0} \renewcommand{\thesection}{S\arabic{section}}
\setcounter{equation}{0} \renewcommand{\theequation}{S\arabic{equation}}
\onecolumngrid
\begin{center}
{\Large Supplementary Material for: \\Bloch oscillations and correlation revivals of high-dimensionally entangled particles}
\end{center}
%\appendix
\vspace{1 EM}
%%%%%%%%%%%%%%%%%% SM %%%%%%%%%%%%%%%%%%%%%%%

\section{Supplementary Figures} 
- Fig S1: Effect of correlation strength.

- Fig S2: Experimental setup.

- Fig S3: Effect of pump astigmatism

- Fig S4 and S5: Effect of $q_0$ for generic energy band structures.

- Fig S6: Measured correlations of input bi-photon wavefunction.

- Fig S7: Single particle evolutions.

\clearpage
\begin{figure}
    \centering\includegraphics[width=\columnwidth]{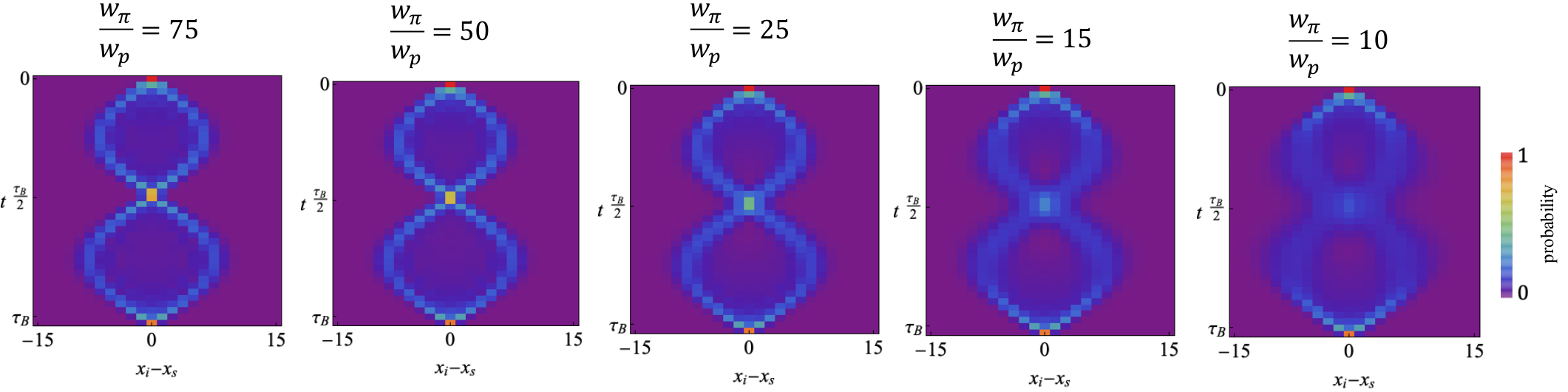}
        \caption{{\bf Intermediate time revival as a function of the correlation strength.} Simulations of the evolution of inter-particle separation for  different input states of the form $\psi(q_i,q_s)=\text{sinc}[(q_i-q_s)^2/w_{\pi}^2]\exp(-(q_i+q_s)^2/w_{p}^2)$. The intermediate time revival smoothly drops with decreasing correlation strenght $w_{\pi}/w_p$.}
    \label{fig:supp1}
\end{figure}

\begin{figure}
    \centering\includegraphics[width=\columnwidth]{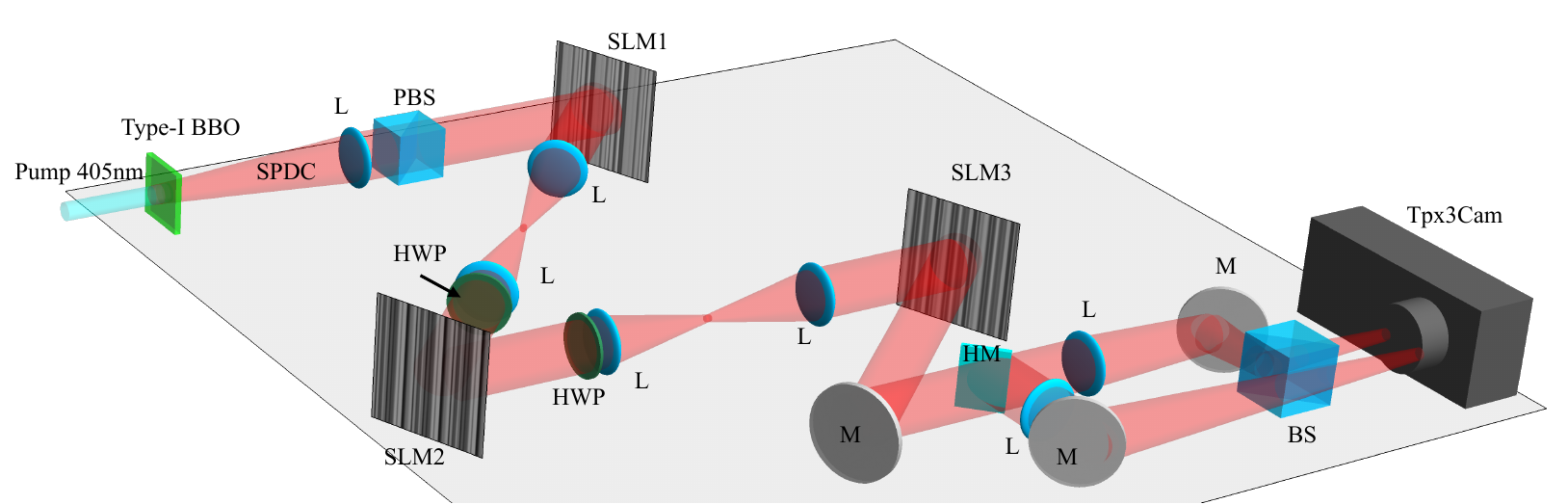}
        \caption{{\bf Detailed experimental setup.} SLM: Spatial light modulator; L: lens; HWP: half wave plate oriented at 22.5°; HM: half mirror; M: mirror; PBS: polarizing beam splitter; BS: 50:50 beam splitter; Tpx3Cam: time stamping camera.}
    \label{fig:supp1}
\end{figure}

\begin{figure}
    \centering\includegraphics[width=0.8\columnwidth]{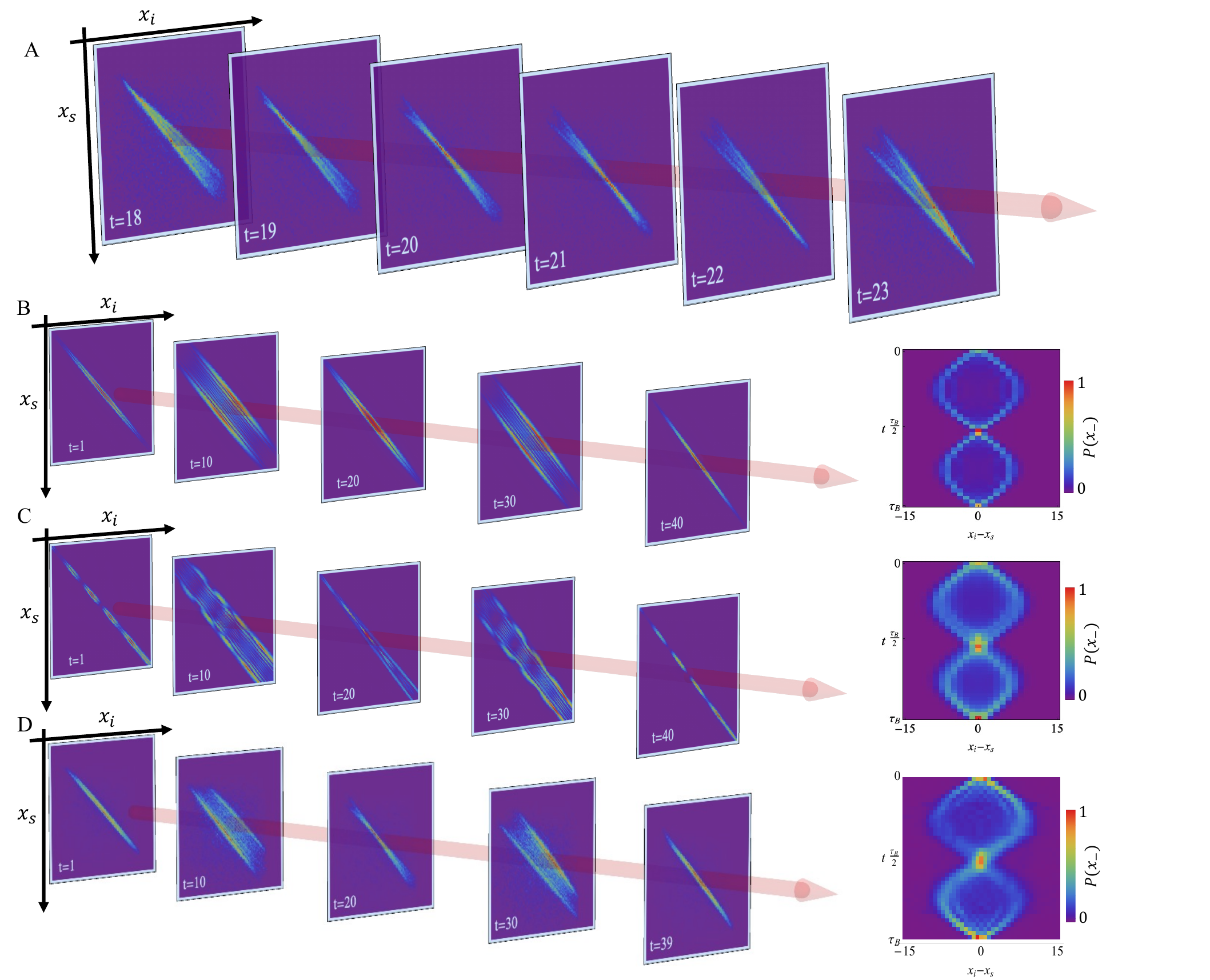}
        \caption{{\bf Simulation of correlation asymmetry and caustic formation induced by pump astigmatism.} A. Experimentally observed correlation caustic at time-steps close to the expected revival time.  B. Theoretical simulations for an input Gaussian pump. C. theoretical simulations that account for pump astigmatism and inclination of the major axis. The modulation along the diagonal is due to the inclusion of a finite number of terms. D. Experimental results reproduced for comparison.}
        \label{fig:supp1}
\end{figure}

\begin{figure*}   
	\centering\includegraphics[width=0.8\textwidth]{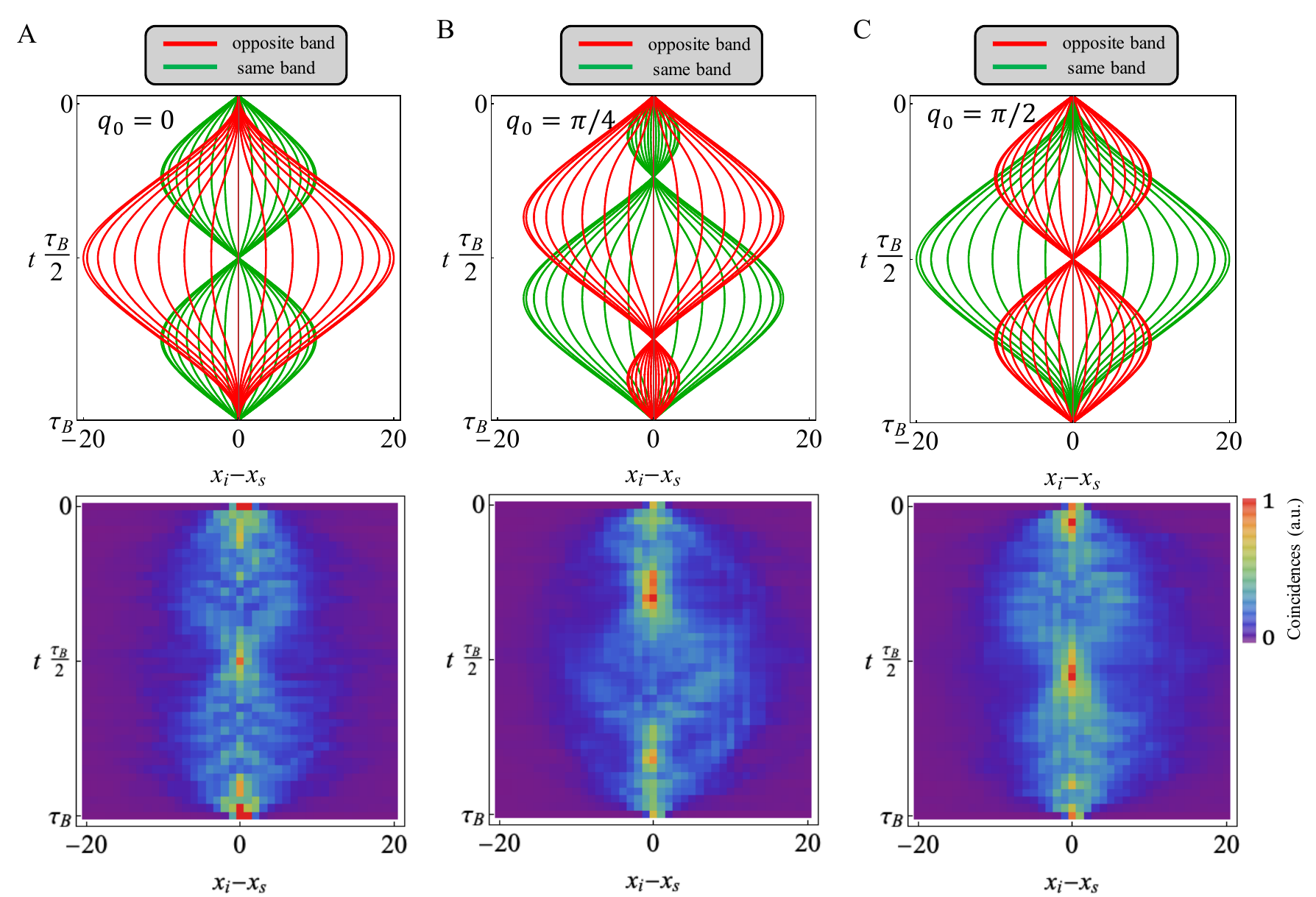}
	\caption{\textbf{Drift of intermediate-time revival induced by global momentum shift}. A: Two-particle ray bundles for zero global momentum shift ($q_0=0$). The behavior is the same as discussed previously: depending on the distribution of the particles among the bands, an intermediate-time revival is either observed or absent. For the initial polarization state $\ket{\phi}=\ket{\mathbf{n}(\pi)}$, as in Fig. \ref{fig:multiband}, an intermediate-time revival is observed. B: Introducing a global momentum shift of $q_0=\pi/4$ shifts the time at which the intermediate-time revival occurs for both ray bundles. In addition, the momentum shift modifies the band occupancy. As a result, unlike the case in panel A, both types of dynamics are observed simultaneously, as though the two bands were occupied with equal probability. C: For $q_0=\pi/2$, we again observe a combination of revival and non-revival dynamics, similar to the case of $q_0=0$. However, the relative contributions of the two behaviors are exchanged. This is a consequence of the different band occupancies arising from the overlap between the initial momentum distribution of the particles and the chosen initial polarization state. The results are shown for $\tau_B=40$ steps.} 
\label{fig:q0effect}
\end{figure*}

\begin{figure}
    \centering\includegraphics[width=0.8\columnwidth]{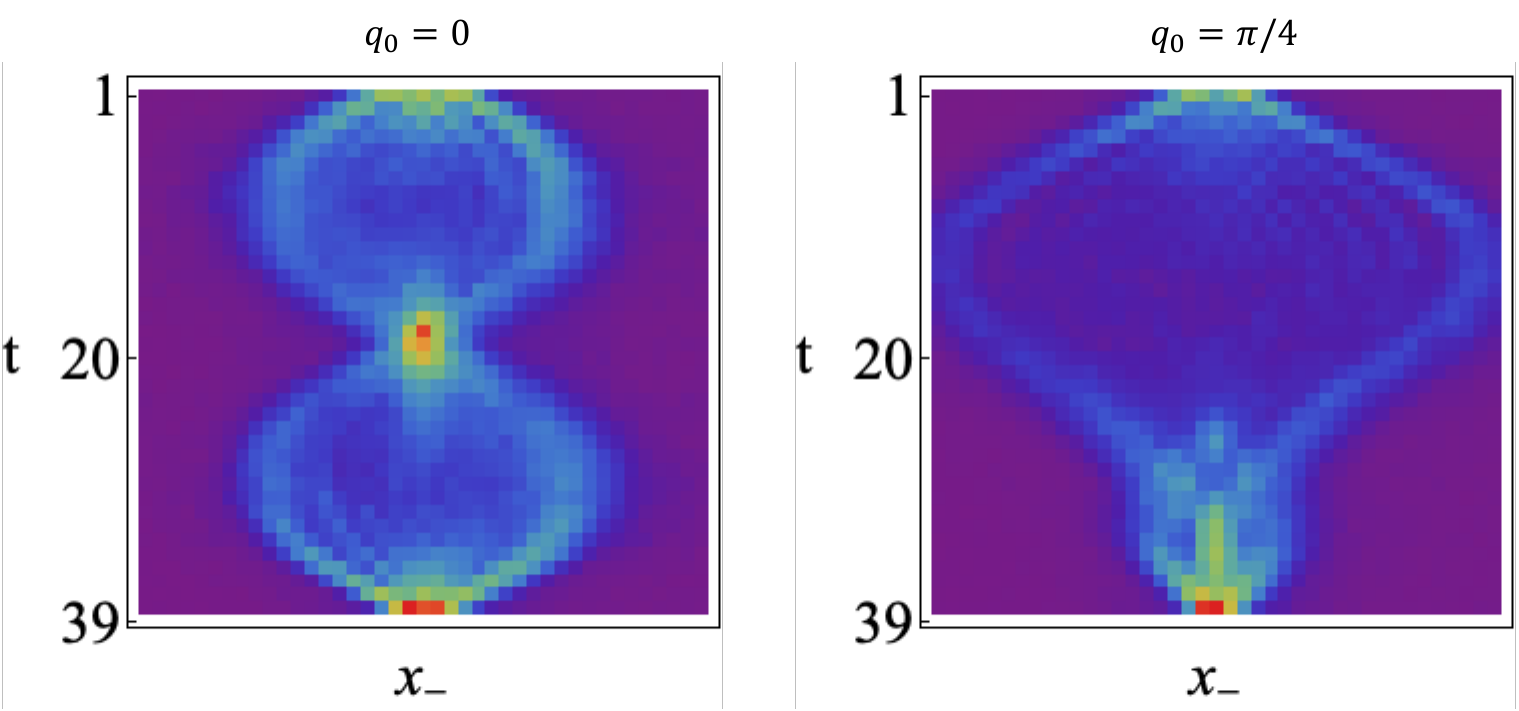}
        \caption{{\bf Effect of global quasi-momentum shift for energy bands with even-order Fourier components.} The experimental results show the effect of $q_0$ on the bi-photon correlations for the energy dispersion $E(q)=\cos(q)+0.2 \cos(2q)$. For $q_0\neq 0$, the intermediate time revival is suppressed by the $\cos(2q)$ contribution.}
        \label{fig:supp1}
\end{figure}

\begin{figure}
    \centering\includegraphics[width=0.8\columnwidth]{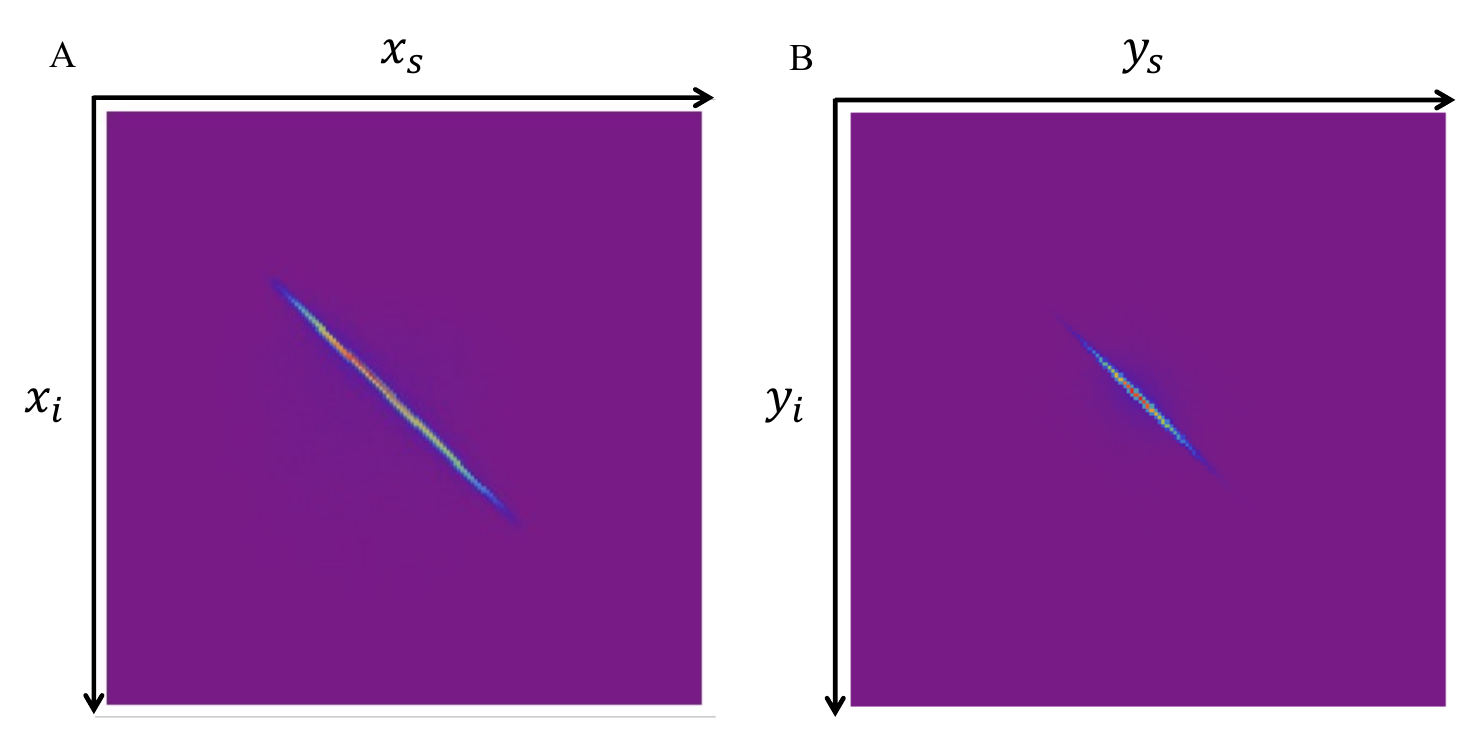}
        \caption{\textbf{Measured spatial correlations of the input SPDC state.} A: x position of signal plotted vs. x position of idler. B: y position of signal plotted vs. y position of idler.}
        \label{fig:supp5}
\end{figure}

\begin{figure}
    \centering\includegraphics[width=0.8\columnwidth]{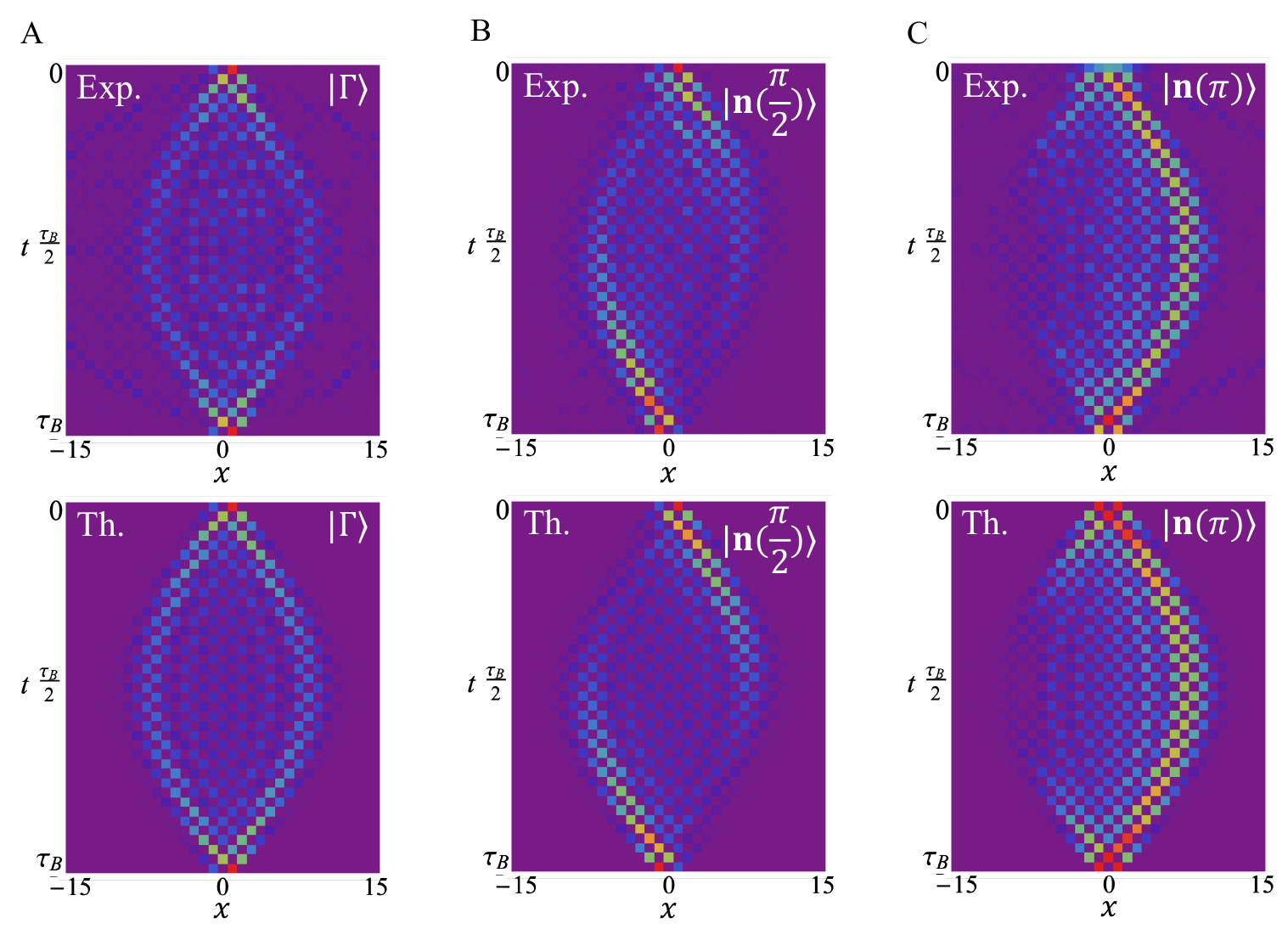}
        \caption{\textbf{Experimental data for 1-particle distributions compared with theoretical simulations.} A: Experimental and theoretical time evolution of a single particle in a two-band system for the initial state $\ket{\Gamma}$. The similarity between the theoretical and experimental results is 0.87. B: Same as panel A, but for the initial state $\ket{\mathbf{n}(\pi/2)}$. The similarity between the theoretical and experimental results is 0.89. C: Same as panel A, but for the initial state $\ket{\mathbf{n}(\pi)}$. The similarity between the theoretical and experimental results is 0.89.}
        \label{fig:supp6}
\end{figure}

%\begin{figure}\centering\includegraphics[width=\columnwidth]{FigS8.pdf}\caption{\textbf{Experimental correlation matrices $V_{ij}$.} Positive entries correspond to regions where non-classical correlations are certified.}\label{fig:supp6}\end{figure}

\end{document}